\documentclass[sigconf]{acmart}

\AtBeginDocument{%
  }

\setcopyright{acmlicensed}
\copyrightyear{2018}
\acmYear{2018}
\acmDOI{XXXXXXX.XXXXXXX}
\acmConference[ICCPS/HSCC'27]{Make sure to enter the correct
  conference title from your rights confirmation email}{June 03--05,
  2018}{Woodstock, NY}
\acmISBN{978-1-4503-XXXX-X/2018/06}

\usepackage{graphicx}          

\usepackage{amsthm}
\usepackage{xcolor}
\usepackage{subcaption}
\usepackage{booktabs}
\usepackage{dsfont}
\usepackage{algorithm}

\usepackage[noend]{algpseudocode}
\usepackage{multirow}
\usepackage{xspace}

\newcommand{\ig}[1]{\textcolor{blue}{[IG: #1]}}

\newcommand{\omegapath}{\omega}

\newcommand{\x}{\boldsymbol{{x}}} 
\newcommand{\w}{\boldsymbol{{w}}}
\newcommand{\omegapathx}{\omegapath^{X}}

\newcommand{\Tau}{\mathcal{T}}
\newcommand{\kernel}{\mathcal{T}}

\newcommand{\reals}{\mathbb{R}}
\newcommand{\naturals}{\mathbb{N}}
\newcommand{\uint}{\naturals_0}

\newcommand{\U}{\mathcal{U}}

\newcommand{\A}{\mathcal{A}}
\newcommand{\LTLf}{LTL$_f$\xspace}

\newcommand{\Prop}{\mathfrak{p}}
\newcommand{\safe}{\text{safe}}
\newcommand{\unsafe}{\text{unsafe}}

\newcommand{\Xsafe}{X_\safe}
\newcommand{\Xunsafe}{X_\unsafe}

\newcommand{\smdp}{\text{SMDP}}
\newcommand{\ismdp}{\text{ISMDP}}
\newcommand{\imdp}{\text{IMDP}}

\newcommand{\condprob}{\theta}
\newcommand{\condprobset}{\Theta}

\newcommand{\Lcal}{\mathcal{L}}
\newcommand{\Scal}{\mathcal{S}}

\newcommand{\Pcal}{\mathcal{P}}

\newcommand{\Vcal}{\mathcal{V}}
\newcommand{\Ucal}{\mathcal{U}}
\newcommand{\Acal}{\mathcal{A}}

\newcommand{\AP}{\mathrm{AP}}
\newcommand{\abs}{\text{abs}}
\newcommand{\Xabs}{X_\abs}
\newcommand{\TV}{\mathrm{TV}}
\newcommand{\Bcal}{\mathcal{B}}
\newcommand{\Fcal}{\mathcal{F}}
\newcommand{\W}{\mathcal{W}}

\newtheorem{lemma}{Lemma}
\newtheorem{proposition}{Proposition}

\newtheorem{definition}{Definition}
\newtheorem{remark}{Remark}
\newtheorem{assumption}{Assumption}
\newtheorem{problem}{Problem}

\begin{document}

\title{Asymptotically Optimal Control Synthesis for Unknown
Stochastic Systems via Interval Set-Valued MDP Abstraction}

\author{Ibon Gracia}
\correspondingauthor
\email{ibon.gracia@colorado.edu}
\orcid{}
\affiliation{%
  \institution{University of Colorado Boulder}
  \city{}
  \state{}
  \country{USA}
}
\author{Morteza Lahijanian}
\email{morteza.lahijanian@colorado.edu}
\affiliation{%
  \institution{University of Colorado Boulder}
  \city{}
  \state{}
  \country{USA}
}





\renewcommand{\shortauthors}{Gracia and Lahijanian}

\begin{abstract}
    Formal control synthesis for stochastic systems with unknown dynamics is often performed through finite abstractions into \emph{Uncertain Markov Decision Processes} (UMDPs). Recently a new UMDP class, namely, \emph{set-valued} MDPs (SMDPs), has been proposed for abstraction of stochastic systems with known dynamics. In this model-based setting and considering specifications given as temporal logics, such abstractions lead to better bounds in the probability that the system at hand satisfies its specifications. Furthermore, SMDPs exhibit asymptotic optimality: the bounds on the satisfaction probability are guaranteed to converge to the optimal satisfaction probability of the original system as the state-space discretization is refined. In this work we generalize the SMDP class by introducing \emph{Interval Set-valued} MDPs (ISMDPs). This UMDP is constructed from trajectory data, which enables abstraction-based control synthesis for \emph{unknown} stochastic systems. Our framework synthesizes a controller for the unknown system via robust value iteration on the ISMDP, which provides satisfaction guarantees that hold with high confidence. Additionally, we ensure efficient control synthesis by developing a dedicated synthesis algorithm for ISMDPs.  We also design an abstraction-refinement framework that, by iteratively refining the partition and gathering more data, guarantees asymptotic optimality. We prove that, for any given (non-zero) near-optimality bound, the refinement scheme terminates in finite time, producing a certified near-optimal controller with high confidence. We numerically validate our method through benchmarks from the literature, showcasing the soundness of our method and its ability to attain tight near-optimality thresholds, as opposed to IMDP-based methods.
\end{abstract}




\received{20 February 2007}
\received[revised]{12 March 2009}
\received[accepted]{5 June 2009}

\maketitle

\section{Introduction}
\label{sec:introduction}

Formal control synthesis provides a
principled framework for designing correct-by-design controllers for safety-critical systems, where meeting prespecified safety and performance levels is paramount. However, real systems often exhibit complex nonlinear dynamics and are subject to external disturbances, often of a stochastic nature, which makes them challenging to model using first principles. Moreover, real systems commonly have complex goals, such as those written in temporal logics, e.g., \emph{linear temporal logic over finite traces} (\LTLf) \cite{de2013linear}. 
A prominent approach to this problem is
\emph{abstraction-based control synthesis}, which obtains a finite-state abstraction, often in the form of a Markov process \cite{abate2010approximate,haesaert2020robust,lahijanian2015formal,gracia2025efficient,lavaei2022automated}, that represents the behavior of the original system. Control synthesis is then performed on the finite
abstraction, yielding a controller for the original system and sound bounds in the probability that the closed-loop satisfies the specification. When the system model is unknown, the abstraction is constructed from observations from the system's trajectories, and the obtained guarantees hold with high confidence. However, most works on formal control for unknown stochastic systems only focus on the problem of finding sound bounds on the satisfaction probability, without ensuring that the gap between the bounds disappears as the abstraction is refined. In this work, we propose a solution to both problems by introducing a new abstraction model: \emph{interval set-valued Markov decision processes} (ISMDPs).

Abstraction-based approaches obtain the finite system representation via state-space partitioning. In order to account for the uncertainty (ambiguity)
introduced by the discretization, several
approaches employ \emph{uncertain} MDPs (UMDPs), which associate each state-action
pair with a set of admissible transition probability
distributions (the ambiguity set of the UMDP). In particular, \emph{interval} MDPs (IMDPs) \cite{givan2000bounded}, which characterize these
sets through lower and upper bounds on individual
transition probabilities, have been widely employed
for formal verification and control synthesis
\cite{lahijanian2015formal,cauchi2019efficiency,
badings2023probabilities,skovbekk2021formal,schon2024data,jiang2022safe,adams2022formal}.

More recently, data-driven abstraction methods have
been developed to address systems whose dynamics or
disturbance distributions are not fully known
\cite{badings2023robust,gracia2024data,
nazeri2025data,jackson2021strategy,jiang2022safe,lavaei2022constructing}. These approaches construct transition
probability bounds from finitely many observations,
typically using statistical concentration inequalities,
and provide formal guarantees with a prescribed
confidence level. Such guarantees establish the
\emph{soundness} of the abstraction: with high
confidence, the abstract model conservatively captures
the transition behavior of the original system.
Consequently, control synthesis on the abstraction
yields certified bounds on the satisfaction probability
of the resulting controller.

Despite these guarantees, an important question
remains: \emph{can the conservatism of a data-driven
abstraction be made arbitrarily small by refining
the state-space partition and collecting additional
observations?} In other words, \emph{can abstraction-based
synthesis be guaranteed to recover a controller
whose performance is arbitrarily close to optimal?}
This property, referred to as \emph{asymptotic
optimality}, is essential for establishing the
completeness, i.e., finit-time termination, of an abstraction-refinement procedure.
Indeed, soundness alone does not ensure that the
computed satisfaction probability bounds converge
to the optimal satisfaction probability of the
original system.

Existing data-driven UMDP abstraction methods for
general stochastic dynamics do not, in general,
provide such asymptotic optimality guarantees.
Furthermore, even if the system model is completely known, \cite{gracia:Onoptimality} shows that
existing methods relying on IMDP abstractions are provably non-asymptotically optimal. The reason is that the resulting abstraction fails to enforce the dependence between transition probabilities to different states, thus introducing many spurious behaviors that the original system can not exhibit.

Several approaches have sought to reduce the
conservatism of IMDP abstractions by incorporating
additional information about the transition
probabilities to sets of successor states, or
\emph{clusters}
\cite{gracia2025efficient,Gracia:L4DC:2025,gracia2025beyond}.
In particular, set-valued MDPs (SMDPs) provide
an alternative representation in which transitions
are characterized by probability distributions
over clusters, with the successor state selected
from the corresponding cluster
\cite{gracia2025beyond}. This representation
is particularly suitable for capturing the
uncertainty induced by the state-space discretization,
since the possible successors of nearby continuous
states can be grouped into clusters whose
diameters decrease as the partition is refined. Consequently, an appropriate SMDP abstraction-refinement procedure is able to guarantee asymptotic optimality and completeness \cite{gracia:Onoptimality}. However, conventional SMDP abstractions require knowledge
of the probabilities associated with these
clusters, limiting their direct applicability
to systems with fully unknown dynamics.

In this paper, we introduce a new class of
UMDP abstractions, termed \emph{interval
set-valued Markov decision processes} (ISMDPs),
and develop a data-driven abstraction-refinement
framework that is complete, and ensures soundness and asymptotic optimality. ISMDPs combine the set-valued transition structure
of SMDPs with interval uncertainty in the
probability of transitioning to clusters.
This representation separates the uncertainty
introduced by state-space discretization from
the statistical uncertainty arising from
finite observations. The former is captured
through clusters of possible successor states,
constructed using the Lipschitz continuity
of the dynamics, whereas the latter is
characterized through statistically estimated
bounds on the probabilities assigned to
these clusters. Our abstraction-refinement
procedure iteratively constructs
ISMDPs, synthesizes controllers through
robust dynamic programming, and improves
the resulting satisfaction probability
bounds through refinement and additional data gathering.
We prove that, for any prescribed near-optimality gap $\varepsilon>0$, the
procedure terminates after finitely
many iterations and returns a controller
whose satisfaction probability is
within $\varepsilon$
the optimum, with high confidence.

The main contributions of this paper
are as follows:
%
\begin{itemize}


    \item We introduce ISMDPs and propose a
    data-driven abstraction procedure for
    stochastic systems with unknown dynamics
    and disturbance distributions. We prove
    that the resulting abstractions are sound
    with a prescribed confidence level.

    \item We establish conditions under which
    the transition ambiguity sets of the
    ISMDP abstraction vanish in Wasserstein diameter. Building
    on this result, we develop an
    abstraction-refinement framework with
    asymptotic optimality guarantees
    proving, with high confidence, finite-time termination for
    any prescribed positive optimality
    tolerance.

    \item We develop a novel robust
    value iteration algorithm that exploits
    the structure of ISMDPs to efficiently compute
    guaranteed satisfaction probability
    bounds and synthesize controllers.

    \item We evaluate the proposed framework
    on numerical benchmarks, demonstrating
    its ability to compute tight satisfaction
    probability bounds and near-optimal
    controllers, in contrast to conventional
    IMDP-based approaches.

\end{itemize}

\section{Basic Notation}

We let $\naturals_0 := \naturals\cup\{0\}$. Given a set $A\subseteq X$, we denote by $\partial A$ the boundary of $A$ and by $\mathds{1}_A:X\to \{0,1\}$ the indicator function of $A$, i.e., the function that returns $\mathds{1}_A(x) = 1$ if $x\in A$ and $0$ otherwise. Let $A$ be a subset of a metric space $(X,\mathrm{dist})$. We denote by $\mathrm{diam}_\mathrm{dist}(A) := \sup_{x,x'\in A} \mathrm{dist}(x,x')$ the diameter of $A$, and omit the dependence on $\mathrm{dist}$ when it is evident. We let $\mathcal B(x,\epsilon) \subset X$ denote the closed $\epsilon>0$-ball centered at $x \in X$. Given subsets $A, B \subset X$, we denote by $A \oplus B$ their \emph{Minkowski sum}. Given a set $X$, we denote by $\Fcal(X)$ its \emph{Borel $\sigma$-algebra} and by $\Delta(X)$ the set of \emph{Borel probability distributions} (measures) over $X$. When the space is equipped with a metric $\mathrm{dist}$, we denote the \emph{Wasserstein distance} between measures $P,P'\in\Delta(X)$ by $\W(P, P') := \inf_{\gamma\in \Gamma(P,P')} \int_{X^2}\mathrm{dist}(x,x')d\gamma(x,x')$, where $\Gamma(P,P') \in \Delta(X^2)$ is the set of probability measures on $X^2$ with marginals $P$ and $P'$.
\section{Problem Formulation}
\label{sec:problem_formulation}

Consider a discrete-time stochastic systems of the form
\begin{align}
\label{eq:sys}
    \x_{t+1} = f(\x_t, u_t, \w_t),
\end{align}
where $\x_t \in X \subseteq \reals^n$ denotes the state of the system at time $t \in \uint$, 
$u_t \in U$ with $|U| < \infty$ denotes the control input\footnote{Finiteness of $U$ is not a restrictive assumption, as it may represent a discretization of a continuous control set or a finite set of controllers}, 
and $\w_t \in W \subseteq \reals^d$ denotes the disturbance. We assume that $(\w_t)_{t \in \uint}$ is an \emph{i.i.d.} stochastic process where each $\w_t$ is distributed according to some probability distribution $P_W$. We assume the vector field $f$ and the distribution $P_W$ are \emph{unknown}. Instead, we impose the following two assumptions:
\begin{assumption}
\label{ass:lipschitz}
    The (possibly nonlinear) vector field $f$ is $L$-Lipschitz on its first argument, uniformly over the remaining ones, i.e., $\|f(x,u,w) - f(x',u,w)\| \le L\|x - x'\|$ for all $x,x'\in X$, $u\in U$ $w\in W$. Furthermore, an upper bound on $L$ is known.
\end{assumption}
\begin{assumption}
\label{ass:data}
    For every state $x\in X$, control $u\in U$ and $N\in\naturals$, we can obtain a set $D_{x,u} := \{\boldsymbol{\hat x}_+^{(1)},\dots,\boldsymbol{\hat x}_+^{(N)}\}$ of i.i.d. samples of the successor state of $(x,u)$, i.e., $\boldsymbol{\hat x}_+^{(i)} = f(x,u,\boldsymbol{\hat w^{(i)}})$, for some unobserved disturbance sample $\boldsymbol{\hat w}^{(i)}\sim P_W$.
\end{assumption}
Despite the strictness of Assumption~\ref{ass:data}, it can easily be satisfied if the data comes from a high-fidelity simulator, as this enables prompting an arbitrary number of samples at any $(x,u)$-pair. For this reason, it is a common assumption in data-driven formal approaches.

Given a time horizon $T \in \naturals_0$, states $x_0,\ldots,x_T \in X$, and controls inputs $u_0,\dots,u_{T-1}\in U$, we let $\omegapathx =x_0 \xrightarrow{u_0}
\ldots \xrightarrow{u_{T-1}} x_T$ denote a finite \textit{trajectory} of System~\eqref{eq:sys} of length $|\omegapathx| = T + 1$. 
We let $\Omega^X_T$ be the set of trajectories of length $T+1$. 
and denote the state of $\omegapathx\in\Omega^X_T$ at time $t\le T$ by $\omegapathx(t)$. 

A time-varying \emph{controller} $\pi := (\pi_0,\dots, \pi_{T-1})$ is a set indexed by time where each $\pi_t$ is a function $\pi_t : \Omega_t^X \rightarrow U$ that maps the current trajectory to the control action $u_t\in U$ at time $t$. 
The vector field $f$ and probability distribution $P_W$ define the (measurable) \emph{transition kernel} $\kernel:\mathcal{F}(X)\times X\times U \rightarrow [0, 1]$
of System~\eqref{eq:sys} which, for each $x\in X$, $u\in U$ and Borel set $F \subseteq X$, determines the probability that the successor state of $(x,u)$ belongs to $F$, i.e.,
$\kernel(F\mid x,u) = \int_W \mathds{1}_{F}(f(x,u,w))P_W(dw)$. Given a controller $\pi$, a time horizon $T\in \naturals$ and an initial condition $x_0$, we denote by $\mathrm{Pr}_{x_0}^\pi$ the probability measure~\cite{bertsekas1996stochastic}, induced by $\Tau$, $\pi$ and $x_0$, over the trajectories of System~\eqref{eq:sys} with length $T$.

Despite $P_W$ being unknown, we impose the following distributional assumption:
\begin{assumption}
    \label{ass:density}
    For all $x\in X$ and $u\in U$, the conditional transition probability distribution $\Tau(\cdot\mid x, u)$ is continuous with respect to the Lebesgue measure, and has a conditional density $\tau(\cdot \mid x,u)$, i.e., for a Borel set $F \in \mathcal{F}(X)$, $\Tau(F \mid x, u) = \int_{F} \tau(y \mid x,u) dy$. Furthermore, the density is bounded, i.e., $\overline \tau := \sup_{x,x'\in X, u\in U}\tau(x'\mid x, u) < \infty$.
\end{assumption}

In this work, we consider specifications that require System~\eqref{eq:sys} to remain within a bounded safe set $\Xsafe\subset X$, while exhibiting behaviors that comply with certain temporal properties related to a finite set of regions of interest $R := \{r_1,\dots, r_{|R|}\}$, where $r_1,\dots,r_{|R|-1} \subset X$ and $r_{|R|} = X\setminus \Xsafe =: X_\unsafe$. Without loss of generality, we assume that $R$ is a partition of $X$. The regions of interest are labeled according to a finite set of \emph{atomic propositions} $\mathrm{AP} := \{\Prop_1,\dots,\Prop_{|\mathrm{AP}|}\}$ and a labeling function $L:X\rightarrow 2^{\mathrm{AP}}$, which maps each state $x$ to the set of atomic propositions that are ``true'' at the region $r \ni x$. For example, we let $\Prop_1 := \Prop_\safe \in L(x)$ for all $x \in \Xsafe$. In this way, each trajectory $\omega^X_T = x_0 \xrightarrow{u_0} \ldots \xrightarrow{u_{T-1}} x_T$
generates the (observation) \emph{trace} 
$l = l_0\dots l_T, $
where $l_t := L(x_t)$.
Formally, our approach considers formal specifications given as \LTLf formulas \cite{Giacomo2013} over the set $\AP$, which describe the behaviors of interest of the system. 

An \LTLf formula is recursively defined as
\begin{align*}
    \varphi := \top \mid \Prop \mid \neg \varphi \mid \varphi_1 \land \varphi_2 \mid \bigcirc\varphi_1 \mid \varphi_1 \mathbin{\mathrm{U}} \varphi_2,
\end{align*}
where $\Prop \in \AP$, $\neg$ (negation) and $\land$ (and) are boolean operators, $\bigcirc$ (next) and $\mathrm{U}$ (until) are temporal operators, and $\varphi_1,\varphi_2$ are \LTLf formulas themselves. Leveraging the $\mathrm{U}$ operator, we define 
$\Diamond$ (eventually) and
$\square$ (globally) as $\Diamond \varphi \equiv \top \mathrm{U} \varphi$ and $\square \varphi \equiv \neg \Diamond \neg \varphi$. The semantics of \LTLf formulae interpret them over finite traces \cite{de2013linear}: we say that trajectory $\omega^X$, with associated trace $l$, satisfies formula $\varphi$, i.e., $\omega^X \models \varphi$, if there exists a prefix of its trace that satisfies $\varphi$. 

In order to require the trajectories of the system remaining in $S_\safe$, we consider formulas of the form $\square \Prop_{\mathrm{safe}}\land \varphi$, where $\varphi$ is an \LTLf formula. Furthermore, in this work we consider the problem of satisfying an \LTLf formula within a given time horizon.

Our optimality analysis requires the regions of interest to satisfy the following standard assumptions:
\begin{assumption}
\label{ass:measure_0}
    Set $X_\safe$ is compact. Furthermore, $\Lcal(\partial r) = 0$ for all $r\in R$.
\end{assumption}
Given a controller $\pi$, an initial state $x_0 \in X$, an \LTLf formula $\varphi$, and a time horizon $T \in \naturals$, we denote by $\mathrm{Pr}_{x_0}^\pi[\varphi, T]$ the probability that the trajectory of system $\mathcal S$ under $\pi$ and with initial state $x_0$ satisfies $\varphi$ within $T$ time-steps. We also denote by $\mathrm{Pr}_{x_0}^*[\varphi, T] := \sup_{\pi} \mathrm{Pr}_{x_0}^\pi[\varphi, T]$ the optimal satisfaction probability.
\begin{problem}[Data-Driven $\varepsilon$-Optimal Control Synthesis]
\label{prob:problem}
    Given transition data from System~\eqref{eq:sys} as per Assumption~\ref{ass:data}, a Lipschitz constant $L$ of System~\eqref{eq:sys} as per Assumption~\ref{ass:lipschitz}, an \LTLf specification $\varphi$, a time horizon $T\in\naturals$, a near-optimality threshold $\varepsilon >0$ and a confidence parameter $\beta \in (0,1)$, synthesize controller $\pi^\varepsilon$ and high probability functions $\underline p^\varepsilon, \overline p^\varepsilon:X \rightarrow [0, 1]$ such that, with confidence at least $1-\beta$,
    \begin{itemize}
        \item  $\mathrm{Pr}_{x_0}^{\pi^\varepsilon}[\varphi] \in [\underline p^\varepsilon(x_0), \overline p^\varepsilon(x_0)]$ for all $x_0\in X$,
        \item $|\mathrm{Pr}_{x_0}^{\pi^\varepsilon}[\varphi] - \text{Pr}_{x_0}^*[\varphi]| < \varepsilon$ for all $x_0\in X$.
        \end{itemize}
\end{problem}


\subsubsection*{Overview of the approach}
Our approach leverages data from System~\eqref{eq:sys} to abstract it into a finite abstraction, namely, interval set-valued MDP (ISMDP). Then, we synthesize a controller for the system via robust value iteration on the abstraction. This process also yields bounds on the probability that the closed-loop system satisfies the satisfaction, which hold with high confidence. This solves the first goal in Problem~\ref{prob:problem}. Despite the aforementioned goal being well-studied, the second goal, namely, near-optimality, has only been tackled for known system models. In order to achieve this second goal, we propose an abstraction-refinement procedure that constructs an infinite sequence of abstractions that is asymptotically optimal with high confidence. This means that, in the limit, the near-optimality gap $\varepsilon$ is zero.

We highlight that, as our approach is data-driven and distribution-agnostic, its results hold with a confidence. This one is related to the possibility of obtaining a dataset that is not representative of the unknown dynamics, and can not be avoided without additional assumptions. Nevertheless, we highlight that our approach admits confidences arbitrarily close to $1$, and is therefore virtually infallible.

\section{Preliminaries on Uncertain MDPs}
\label{sec:preliminaries}

In this section we define the UMDP models, as well as their semantics, that we use as abstractions of System~\eqref{eq:sys}. We start with the general UMDP class\footnote{In this work we limit ourselves to $(s,a)$-rectangular UMDPs \cite{nilim2005robust}}.
\begin{definition}[UMDP]
    \label{def:UMDP}
    A UMDP is a tuple $\U := (S,A,\Pcal,\AP,L)$ where $S$ is a finite set of states, $A$ is a finite set of actions, 
    $\Pcal = \{\Pcal_{s,a} \mid s\in S, a \in A$\},
    where $\Pcal_{s,a}$ is the set of transition probability distributions, or ambiguity set, corresponding to the pair $(s, a)$, $\AP$ is a set of atomic propositions, and $L:S\to2^\AP$ is the labeling function\footnote{With a slight abuse of notation, we let $L$ denote the labeling function of both System~\eqref{eq:sys} and the UMDP.}.
\end{definition}
Given a UMDP 
$\Ucal$
and a time-horizon, we denote by $\Omega_T$ the set of all paths of $\Ucal$ with length $T$.

A Markovian and stationary \emph{strategy} of $\U$ is a function $\sigma: S \to A$ that maps the current state to an action. Similarly, an \emph{adversary} is a function $\xi:S\times A\to \Delta(S)$ that maps the current state $s\in S$ and action $a\in A$ to a probability distribution $P\in\Pcal_{s,a}$. Given a strategy $\sigma$, an adversary $\xi$ and an initial condition $s_0\in S$, the UMDP $\Ucal$ collapses to a Markov chain, with a unique probability measure over $\Omega_T$, for each $T\in\naturals$.

A common UMDP abstraction in the literature is interval MDP (IMDP), whose transition set is a multidimensional interval.
\begin{definition}[IMDP]
    \label{def:imdp}
    An IMDP is a UMDP $\U^\imdp =$ \newline $(S,A,\Pcal^\imdp,\AP,L)$ where, for each $s\in S$ and $a\in A$, the set of transitions $\Pcal_{s,a}^\imdp$ of $\U^\imdp$ is defined as
    \begin{align}
    \label{eq:Gamma_imdp}
        \Pcal_{s,a}^\imdp = \bigg\{P \in \Delta(S) :  \forall s'\in S, \; P(s') \in [\underline P(s,a,s'), \overline P(s,a,s')] \bigg\}, 
    \end{align}
    with $0\le\underline P(s,a,s')\le \overline P(s,a,s')\le 1$ being referred to as the \emph{transition probability intervals}.
\end{definition}
%

The previous definition reveals that IMDPs represent the transitions of System~\eqref{eq:sys} by bounding the probability of transitioning to each $s'\in S$ individually. However, this representation too conservative, as it fails to introduce coupling between the transitions to different states. In turn, this conservatism might lead to poor synthesis outcomes \cite{Gracia:L4DC:2025} that might not be possible to improve through refinement \cite{gracia:Onoptimality}.

In order to avoid the issues of IMDP abstractions, in this work we introduce interval set-valued MDPs (ISMDP) as abstractions of System~\eqref{eq:sys}. ISMDPs are a generalization of the set-valued MDP (SMDP) class \cite{gracia2025beyond}, which is defined below. For simplicity and without loss of generality, we assume that all state-action pairs share the same set of clusters.
\begin{definition}[SMDP]
    \label{def:smdp}
    For each $s\in S$ and $a\in A$, let $Q \subseteq 2^S$ be a set of clusters of states, i.e, $q\subseteq S$ for each $q\in Q$.
    An SMDP is a UMDP $\U^\smdp = (S,A,\Pcal^\smdp,\AP,L)$ where, for each $s\in S$ and $a\in A$, the set of transitions $\Pcal_{s,a}^\smdp$ of $\U^\smdp$ has the following structure: let 
    $$\condprob := \big(\condprob(\cdot \mid q) \big)_{q \in Q} \in \prod_{q \in Q} \Delta(q) =: \condprobset$$ 
    denote an assignment of a conditional probability distribution $\condprob(\cdot \mid q)$ to each cluster $q\in Q$. Let $P(\cdot ;\condprob) \in \Delta(S)$ denote the distribution induced 
    by $\condprob \in \condprobset$, such that, for each $s' \in S$, $P(s' ;\condprob)$ is the (total) probability that the successor is $s'$, i.e.,
    \begin{align}
        \label{eq: SMDP_successor_prob}
        P(s' ;\condprob) = \sum_{q \in Q : s' \in q } \condprob(s' \mid q) P^Q(q),
    \end{align}
    where $P_{s,a}^Q \in \Delta(Q)$ is a fixed probability distribution over the clusters in $Q$. Therefore, for all $s\in S$ and $a \in A$,
    \begin{align}
    \label{eq:Gamma_smdp}
    \Pcal_{s,a}^\smdp := \{P(\cdot ;\condprob) : \condprob \in \condprobset\}.
    \end{align}
\end{definition}
\begin{remark}
    To make the dependence of the sets $\Pcal_{s,a}^\smdp$ on the distributions $P_{s,a}^Q$ explicit, we often write $\Pcal_{s,a}^\smdp(P_{s,a}^Q)$. Similarly, we write $\Pcal^\smdp(P^Q)$ and $\Ucal^\smdp(P^Q)$ for  $P \equiv (P_{s,a}^Q)_{s\in S,a\in A}$.
\end{remark}


UMDP abstractions are constructed by first partitioning the state-space $X$ into a finite number of regions that respect the regions of interest of System~\eqref{eq:sys}. We denote such partitions as $R$-respecting.
\begin{definition}[$R$-Respecting Partition]
\label{def:partition_respecting}
    A finite partition $B = \{b_1, \ldots, b_{|B|}\}$ of $X$ is denoted $R$-respecting  if, for each $b\in B$ and $r\in R$, it holds that either $b\subseteq r$ or $b\subseteq X\setminus r$. We let $S$ denote the set of representative points of $B$, such that each $b_i\in B$ is associated to the a point $s_i\in X$ satisfying $s_i \in b_i$. Furthermore, we let $\rho:X\to S$ be the \emph{refinement function}, which maps each state $x\in X$ to the region $b\in B$ that it belongs to. We also write $\rho^{-1}(s) = b$ for $b\in s$.
\end{definition}

Once obtained an $R$-respecting partition $B$ of $X$, with set of representative points $S$, the latter becomes the state-space of the UMDP abstraction. The purpose of $B$ being $R$-respecting is ensuring that all continuous states $x\in X$ represented by the same
abstract state have identical labels. Throughout the paper and, with a slight abuse of notation, we let $s\in S$ denote both a point in $X$ and a state of the abstraction.

In this work we also let the set of actions of every UMDP abstraction be $A := U$. In order to provide guarantees regarding task completion, the abstraction must be sound, i.e., it must capture all behaviors of interest of System~\eqref{eq:sys}. In the context of UMDP abstractions, this means that the transition sets of the abstraction must contain the transition probabilities of the original system. This notion is formalized below.
\begin{definition}[Soundness]
\label{dfn:soundness}
    Given a UMDP abstraction $\Ucal := (S, A, \Pcal,\AP,L)$ of System~\eqref{eq:sys} with partition size $\eta>0$, we say that $\Ucal$ is a \emph{sound abstraction} of System~\eqref{eq:sys} if (i) for each $x\in \Xsafe$ with $\rho(x) = s$ and $a\in A$, the probability distribution $P_{x,a} \in \Delta(S)$, where $P_{x,a}(s') := \Tau(\rho^{-1}(s') \mid x,a)$ for all $s'\in S$, satisfies that $P_{x,a} \in \Pcal_{s,a}$, and (ii) for each $x\notin \Xsafe$ and $a\in A$, the ambiguity set is $\Pcal_{s,a} = \{\delta_s\}$ with $s = \rho(x)$.
\end{definition}
\section{Abstraction}
\label{sec:abstraction}

In this section, we describe our approach to obtain a data-driven UMDP abstraction of the unknown System~\eqref{eq:sys}. Specifically, we construct an ISMDP, which enables accounting for two distinct sources
of uncertainty: (i) the ambiguity in the transition
probabilities of the abstract states, introduced by assigning the same abstract state to all $x\in X$ it represents, and (ii) the
statistical uncertainty arising from the data-driven construction of the abstraction. We capture these uncertainties by
combining the set-valued transition structure of SMDPs with statistical (interval) bounds on the probabilities associated to said transitions.

We first describe the state-space
partition employed by our abstraction procedure, followed by the formal definition of our ISMDP abstraction. In order to obtain an ISMDP abstraction ensuring asymptotic optimality, besides being $R$-respecting, the partition $B$ of the state space must satisfy the following two requirements: (i) the
partition must be sufficiently fine in the proximity of $\Xsafe$; (ii) contrary to existing methods, the unsafe set $X_\unsafe$ must be discretized into thin unbounded regions. As shown later in Theorem~\ref{thm:ambiguity_diam}, conditions (i) and (ii) ensure that the ambiguity introduced
by the discretization vanishes as the partition is refined. In turn, the vanishing of ambiguity is one of the key ingredients for asymptotic optimality of our method. We highlight that these two conditions are not necessary if the only goal of the abstraction is to synthesize a sound and formally guaranteed controller.

By compactness of $X_\safe$, and without loss of generality, we define the compact hyper-rectangle $\Xabs$, with $X\supseteq \Xabs \supset \Xsafe$ and $\mathrm{dist}(\partial\Xabs,\Xsafe) > 0$. We partitions $\Xabs$ into bounded regions, whereas we let $X\setminus \Xabs$ be partitioned into regions that are possibly unbounded.
\begin{definition}[ISMDP Partition]
\label{def:partition_ismdp}
    Given $\eta>0$, let $ B_1$ be an $R$-respecting partition of $\Xabs$ into regions of diameter at most $2\eta$. Let $S_1 :=\{s_1,\dots,s_{|B|}\} \subset \Xabs$ 
    be a set of representative points such that, for every $b_i\in B$, its representative point $s_i$ satisfies $s_i\in \mathrm{int}(b_i)$ and $\|x - s\| \le \eta$ for all $x\in b_i$. Next, Define $B_2$ as the finite partition of $X\setminus\Xabs$, into rectangular regions, where each $b_i \in B_2$ satisfies that $\partial b_i\cap \partial X \neq \emptyset$ and its representative point $s_i\in b_i$ lies at a distance of at most $2\eta$ from the representative point of the neighboring regions $\{b_j\in B_1\cap B_2 : \partial b_j\cap b_i \neq \emptyset\}$.
    Let $S_2$ denote the set of representative points of the regions in $B_2$. 
    
    We define the partition and the set of representatives as $B := B_1\cup B_2$ and $S := S_1 \cup S_2$, resectively.
\end{definition}
When employing different partitions, we distinguish them by using $\eta$ as a superscript (e.g., $B^\eta$, $S^\eta$, $\rho^\eta$).

Our abstraction choice
builds on the SMDP class and tightly accounts for the discretization error through set-valued transitions \cite{gracia2025beyond}. Although SMDPs are a good abstraction choice when the system model is known, as the probability associated with each
cluster is easy to obtain, it is unclear how to obtain such an abstraction in a data-driven setting. To address this challenge, we introduce interval
set-valued MDPs (ISMDPs), which generalize SMDPs by allowing
the probability distributions over clusters to be uncertain, and bound them in interval-based ambiguity sets. 

\begin{definition}[ISMDP]
    \label{def:ismdp}
    Let $\U^\smdp := (S,A,\Pcal^\smdp,\AP,L)$ be an SMDP as per Definition~\ref{def:smdp}., with set of clusters $Q$. Let, $P^Q \equiv (P_{s,a}^Q)_{s\in S,a\in A}$, with $P_{s,a}^Q$ denoting the probability distribution over clusters for the state-action pair $(s,a)$. For each $s\in S$ and $a\in A$, define the interval ambiguity set
    \begin{align}
    \label{eq:GammaQ}
        \Pcal_{s,a}^Q := \bigg\{P^Q \in \Delta(Q) :
        \forall q\in Q, \; P^Q(q) \in [\underline P(s,a,q), \overline P(s,a,q)] \bigg\}.
    \end{align}
    of probability distributions over $Q$, where $0 \le \underline P(s,a,q) \le \overline P(s,a,q)$ $\le 1$ for all $q\in Q$, and $\epsilon>0$. Given the SMDP $\Ucal^\smdp$ and the ambiguity sets $\Pcal_{s,a}^Q$, an ISMDP is another UMDP $\Ucal^\ismdp = (S,A,\Pcal^\ismdp,\AP,L)$ where, for each $s\in S$ and $a\in A$, the set of transitions $\Pcal_{s,a}^\ismdp$ is
    \begin{align}
    \label{eq:Gamma_ismdp}
        \Pcal_{s,a} := \bigcup_{P^Q\in \Pcal_{s,a}^Q} \Pcal_{s,a}^\smdp(P^Q).
    \end{align}
\end{definition}

ISMDPs capture ambiguity arising from the discretization of the state space and the one associated with estimating unknown probabilities from data. As proved in Sections~\ref{sec:soundness} and \ref{sec:optimality}, an appropriately constructed ISMDP abstraction is sound and ensures asymptotic optimality of an abstraction-refinement approach.

We construct a data-driven ISMDP abstraction
of System~\eqref{eq:sys} in two steps. First, we associate each abstract state $s_i\in S$
with a cluster obtained by enlarging its corresponding region $b_i\in B$ according to the Lipschitz constant
and the partition size $\eta$. 
Second, we construct a data-dependent region containing
the observed successors and identify the clusters
associated with the abstract regions intersecting it. Then, we estimate the transition probabilities to the clusters using empirical frequencies and concentration inequalities, effectively representing them as an ambiguity set. 
The resulting intervals account for finite-sample
uncertainty, while a constraint on their total
probability mass accounts for transitions outside
the data-dependent region. We formally define the abstraction below.
\begin{definition}[ISMDP Abstraction]
    \label{def:ismdp_abstraction}
    Let $\epsilon \in (0,1)$ and $B$ be a partition of $X$ as per Definition~\ref{def:partition_ismdp}, with partition size $\eta >0$ and set of representative points $S$. For each $s\in S$, define the cluster $q_{s} := \{s'\in S : \rho^{-1}(s') \cap \left( \rho^{-1}(s)\oplus \Bcal(0, L\eta) \right) \neq \emptyset \}$, and let $Q := \{q_s: s\in S\}$. For each $s\in S$ and $a\in A$, let $D_{s,a} := \{\boldsymbol{\hat x}_+^{(i)}\}_{i=1}^N$ be a data set of $N$ i.i.d. observed successor states $\boldsymbol{\hat x}^{(i)}_+ = f(s,a,\boldsymbol{\hat w}^{(i)})$ of $(s,a)$ for some unobserved disturbance sample $\boldsymbol{\hat w}^{(i)} \sim P_W$. For each $s\in S_\safe$ and $a\in A$, define the ambiguity set $\Pcal_{s,a}^Q$ as the interval ambiguity set in Expression~\eqref{lemma:GammaQ} with the following interval bounds for all $q_{s'}\in Q$:
    \begin{align*}
        \underline P(s,a,q_{s'}) := \frac{|\{i \le N : \rho(\boldsymbol{\hat x}^{(i)}_+)=s'\}|}{N} -\epsilon\\
        \overline P(s,a,q_{s'}) := \frac{|\{i \le N : \rho(\boldsymbol{\hat x}^{(i)}_+)=s'\}|}{N} +\epsilon
    \end{align*}
    Let $\Ucal^\smdp(P^Q) := (S,A,\Pcal^\smdp(P^Q),\AP,L)$ be an SMDP as per Definition~\ref{def:smdp}, with set of clusters $Q$, $A := U$, and transition sets $\Pcal_{s,a}^\smdp(P_{s,a}^Q)$, each parametric on some distribution $P_{s,a}^Q\in \Pcal_{s,a}^Q$, for all $s\in S_\safe$ and $a\in A$, and let $\Pcal_{s,a}^\smdp = \{\delta_{s}\}$ for all $s\notin S_\safe$ and $a\in A$. Given $\Ucal^\smdp(P^Q)$ and $\Pcal^Q$, we define the ISMDP abstraction of System~\eqref{eq:sys} as $\U^\ismdp = (S,A,\Pcal^\ismdp, \AP,L)$, where the transition set associated to $s\in S$ and $a\in A$ is as per Equation~\eqref{eq:Gamma_ismdp}.
\end{definition}

\subsection{Soundness of the ISMDP Abstraction}
\label{sec:soundness}

In this section, we analyze the ISMDP abstraction in Definition~\ref{def:ismdp_abstraction}, assessing its soundness.

In order to be sound, data-driven UMDP abstraction must account for both
the uncertainty introduced by the state-space discretization
and the statistical uncertainty associated with
finite observations. Our ISMDP abstraction does so by leveraging, respectively, Lipschitz continuity of $f$ and concentration inequalities.

We now state the following technical lemma, which shows how to construct an interval ambiguity set from data. We later use the lemma to learn an ambiguity sets for the probability distributions that govern the transition to clusters of states.
\begin{lemma}
\label{lemma:GammaQ}
    Consider a partition $B$ of $X$ with set of representative points $S$ and a probability distribution $P \in \Delta(X)$. Let $\boldsymbol{\hat x}^{(1)},\dots, \boldsymbol{\hat x}^{(N)}$ be $N$ i.i.d. samples from $P$ and $\beta_\text{pair}, \epsilon \in (0,1)$. Define the ambiguity set $\widetilde \Pcal^\imdp \subseteq \Delta(S)$ as per Equation~\eqref{eq:Gamma_imdp}, with interval bounds
    \begin{align*}
        \underline P(s') := \frac{|\{i \le N : \boldsymbol{\hat x}^{(i)} \in \rho^{-1}(s')\}|}{N} -\epsilon,\\
        \overline P(s') := \frac{|\{i \le N : \boldsymbol{\hat x}^{(i)} \in \rho^{-1}(s')\}|}{N} +\epsilon,
    \end{align*}
    for all $s'\in S$. If $N \ge  \lceil \log\left(4|S|/(\beta_\text{pair}\right))/(2\epsilon^2)\rceil$, it holds that $P\in \Pcal^\imdp$ with confidence at least $1-\beta_\text{pair}$.
\end{lemma}
\begin{proof}{Proof.}
    For each $s\in S$, Hoeffding's inequality guarantees that $P(s) \in [\underline P(s), \overline P(s)]$ with confidence at least $1 - \beta^\text{pair}/|S|$. Combining the confidences for all $s\in S$ through the union bound we obtain that $P \in \Pcal^\ismdp$ with overall confidence at least $1-\sum_{s\in S} \beta_\text{pair}/|S|$. This concludes the proof.
\end{proof}

Leveraging Lemma~\ref{lemma:GammaQ}, we formally prove soundness below.
\begin{theorem}[Soundness]
    \label{thm:soundness}
    Let $(D_{s,a})_{s\in S,a\in A}$ be datasets of size $N$ and $\U^\ismdp$ be an ISMDP of System~\eqref{eq:sys} obtained as per Definition~\ref{def:ismdp_abstraction} for some $\beta_\text{abs}\in(0,1)$ and $\epsilon \in (0,1)$ satisfying
    \begin{align*}
        N \ge \left\lceil \frac{1}{2\epsilon^2} \log\left(\frac{4|S|^2|A|}{\beta_\text{abs}}\right)\right\rceil.
    \end{align*}
    Then, $\U^\ismdp$ is a sound abstraction of System~\eqref{eq:sys} with confidence at least $1-\beta_\text{abs}$.
\end{theorem}
\begin{proof}
    Let $s\in S_\safe$, $a\in A$, and pick $x\in b = \rho^{-1}(s)$. Define $P_{x,a}\in \Delta(S)$ such that $P_{x,a}(s') = \kernel(\rho^{-1}(s') \mid x, a)$ for all $s'\in S$. By the law of total probability, we obtain that, for all $s'\in S$, $P_{x,a}(s') = \sum_{s_i\in S} P_W[f(x,a,w) \in \rho^{-1}(s') \land f(s,a,w) \in \rho^{-1}(s_i)]$. Denote $c_i := \{w\in W : f(s,a,w) \in \rho^{-1}(s_i)\}$ for all $s_i\in S$, and note that $C:=\{c_1,\dots,  c_{|S|}\}$ is a partition of $W$. Note that, by Lipschitz continuity of $f$, it holds that $f(x,a,w) \in B(f(s,a,w), L\eta)$ for every disturbance realization $w\in W$. Therefore, if $w$ is such that $f(s,a,w) \in \rho^{-1}(s_i)$, then $f(x,a,w) \in \rho^{-1}(s_i)\oplus \Bcal(0,L\eta)$ and, by definition of $q_{s_i}$, $s'\in q_{s_i}$. Hence, we can write $P_{x,a}(s') = \sum_{c_i\in C : s' \in q_{s_i}} P_W[f(x,a,w) \in \rho^{-1}(s') \land w \in c_i]$. For all $s' \in S$ and $i \in \{1,\dots,|C|\}$, let $\condprob_{x,a}(s' \mid q_i)$ denote the conditional probability of $f(x,a,w) \in \rho^{-1}(s')$ given that $w\in c_i$, i.e., $\condprob_{x,a}(s' \mid q_i) := P_W[ f(x,a,w) \in \rho^{-1}(s') \land w\in c_i]/P_W(c_i)$. Next, we check that $\condprob_{x,a}$ is supported on $q_i$, i.e., $\sum_{s'\in q_i} \condprob_{x,a}(s' \mid q_i) = 1$. Since $C$ is a partition of $W$, the events $\{w\in c_i : f(x,a,w) \in b_k\}$ and $\{w\in c_i : f(x,a,w) \in b_l\}$ are disjoint for all $b_k, b_l \in B$ with $b_k \neq b_l$. Hence, Boole's inequality is tight and yields
    \begin{align*}
        \sum_{s'\in q_i} \condprob_{x,a}(s' \mid q_i) = \sum_{s' \in q_i}\frac{P_W[f(x,a,w) \in \rho^{-1}(s') \land w\in c_i ]}{P_W(c_i)}\\
        = \frac{P_W [ f(x,a,w) \in \cup_{s'\in q_i} \rho^{-1}(s') \land  w\in c_i]}{P_W(c_i)}.
    \end{align*}
    Note that, by definition of $q_i$, if $w\in c_i$, then $f(s,a,w) \in \rho^{-1}(s_i)$ and $f(x,a,w) \in \cup_{s'\in q_i}$. Therefore, it holds that $\sum_{s'\in q_i} \condprob_{x,a}(s' \mid q_{s''}) = 1$, and thus $\condprob(\cdot \mid q_i)\in \Delta(q_i)$.
    Hence, $P_{x,a}(s') = \sum_{c_i\in C : s' \in q_i} \condprob(s' \mid q_i) P_W(c_i)$ for some $\condprob \in \Theta_{s,a}$, and this result holds for all $x\in b$. Next, denote $P_{s,a}^Q(q_i) := P_W(c_i)$ for all $q_i\in Q$, and note that, if $P_{s,a}^Q \in\Pcal_{s,a}^Q$, then $P_{x,a}\in \Pcal_{s,a}$ for all $x\in b$. Let $\beta_\text{pair} := \beta_\text{abs}/(|S||A|)$. By Lemma~\ref{lemma:GammaQ}, it holds that $P_{s,a}^Q\in \Pcal_{s,a}^Q$ with confidence at least $1-\beta_\text{pair}$. Therefore, it holds that $P_{x,a} \in \Pcal_{s,a}$ for all $x\in b$ with confidence at least $1-\beta_\text{pair}$. Taking the union bound over all states and actions yields that $P_{x,a}\in\Pcal_{s,a}$, with $s= \rho(x)$, for all $s\in S$ and $a\in A$ and with overall confidence $1-\sum_{s\in S, a\in A} \beta_\text{pair} = 1-\beta_\text{abs}$. This concludes the proof.
\end{proof}

As mentioned before, the ISMDP abstraction ensures soundness by accounting for the discretization and learning errors. Specifically, by defining the clusters as regions $b\in B$ enlarged by the Lipschitz ball $\Bcal(0,L\eta)$, we account for the discretization error. Note that, by Lipschitz continuity of $f$, for each $s,s'\in S$, $a\in A$ and $w\in W$, if $f(s,a,w)\in b'$, with $b = \rho^{-1}(s')$, then $f(x,a,w)\in b'\oplus \Bcal(0,L\eta)$ for all $x\in b = \rho^{-1}(s)$. Thus the Lipschitz-enlargement of $b'$ accounts for the fact that the dataset $D_{s,a}$ is obtained by sampling successors of $s$,  and not for a different point $x\in b$. Second, the ISMDP accounts for the learning error by obtaining statistical bounds on the probabilities of transitioning to the clusters. Specifically, for each state-action pair $(s,a)$, it leverages the dataset $D_{s,a}$ to construct an ambiguity set $\Pcal^Q_{s,a}$ for the distribution that governs the transition to the clusters of the ISMDP. By Lemma~\ref{lemma:GammaQ}, $\Pcal^Q_{s,a}$ contains said distribution with high confidence.


\begin{remark}[Relation with Model-Based SMDP Abstractions]
    In the model-based setting, obtaining sound SMDP abstractions relies on partitioning the disturbance space $W$ and obtaining the reachable set of each region
    \cite{gracia2025beyond}
    . However, if the disturbances are non-additive and $f$ is unknown, one cannot leverage an arbitrary partition of $W$, or compute the exact probability of a disturbance realization being in a specific region. Instead, our approach leverages state samples. As the proof of Theorem~\ref{thm:soundness} reveals, for a given state-action pair $(s,a)$, the state-space partition induces a partition $C = \{c_1,\dots, c_{|S|}\}$ on $W$. Therefore, there is a unique probability distribution $P_{s,a}^Q$ over $Q$ satisfying $P_{s,a}^Q(q_i) = P_W(c_i)$. Furthermore, it holds that $f(x,a,w)\in \rho^{-1}(s_i) \oplus \Bcal(0,L\eta)$ for all $x\in \rho^{-1}(s)$ and $w\in c_i$. In consequence, by definition of the cluster $q_i$, the transition will be to this cluster with probability $P_W(c_i)$. This means that, if the distributions $P^Q\equiv(P_{s,a}^Q)_{s\in S,a\in A}$ were known, the abstraction would simply be the SMDP $\Ucal^\smdp(P^Q)$ in Definition~\ref{def:ismdp_abstraction}. However, these probabilities are uncertain, motivating their estimation, using data, as the ambiguity sets $\Pcal_{s,a}^Q$, which adds another layer of ambiguity to the abstraction, transforming the SMDP into an ISMDP.
\end{remark}

\begin{remark}[Alternative Cluster Design]
    Definition~\ref{def:ismdp_abstraction} is not the only way to construct a sound ISMDP abstraction of System~\eqref{eq:sys}, as other choices of the clusters $q\in Q$ also ensure soundness. For example, one could consider a partition $\tilde S$ of $S$ into disjoint sets of abstract states $\tilde s \subseteq S$, and then define the clusters $q_{\tilde s}\in Q$ as the subset of $S$ whose associated regions intersect the set $\cup_{s\in \tilde s} \rho^{-1}(s)\oplus \Bcal(0, L\eta)$ for $\tilde s \in \widetilde S$. This choice also induces a partition on $W$ with elements $\{w\in W : f(s,a,w)\in \cup_{s'\in\tilde s} \rho^{-1}(s')\}$. The proof of soundness for this choice then follows the same logic as that of Theorem~\ref{thm:soundness}. In fact, these are the kind of clusters we consider in our numerical experiments.
    
    A third choice, which employs similar clusters to those in the model-based setting \cite{gracia2025beyond} is to consider the sets $(B(f(s,a,w), L\eta))_{w\in W}$, and define the cluster $q \in Q$ as the smallest subset of $S$ that ensures $B(f(s,a,w), L\eta)\subseteq \cap_{s'\in q} \rho^{-1}(s')$. The partition on $W$ induced by this cluster choice has as elements $c_i := \{w\in W : B(f(s,a,w), L\eta)\subseteq \cap_{s'\in q_i} \rho^{-1}(s')\}$ for all $q_i\in Q$. However, the number of different clusters, even when ignoring unrealistic, e.g., non-adjacent ones, ones by taking into account the diameter of $B(f(s,a,w), L\eta)$, is far too large for a data-driven setting. In such a scenario, the effect of estimating multiple probabilities through concentration inequalities is often extreme conservatism \cite{Gracia:L4DC:2025}. Additionally, obtaining such an ISMDP abstraction requires remarkably higher computational resources. The main reason is that it involves counting realizations of the random set $B(f(s,a,w), L\eta)$, whereas obtaining an abstraction as per Definition~\ref{def:ismdp_abstraction}only requires counting those of the random variable $f(s,a,w)$.
\end{remark}

\begin{remark}
\label{rem:support}
    In the setting of data-driven abstractions, a technique that drastically reduces conservatism is support estimation \cite{Gracia:L4DC:2025}. This technique involves learning a set that contains the successor state of a given state-action pair with high probability. Bounding this probability and introducing the bound as an additional constraint in Expression~\eqref{eq:GammaQ} significantly tightens the ambiguity set. Consequently, it reduces the conservatism of the ISMDP abstraction while preserving soundness, asymptotic optimality and completeness. In Section~\ref{sec:support} we describe in detail how to incorporate this technique in our framework, establishing soundness and optimality.
\end{remark}

\section{Control Synthesis}
\label{sec:synthesis}

In this section, we describe our framework to solve Problem~\ref{prob:problem}, which leverages the ISMDP abstraction procedure introduced in Section~\ref{sec:abstraction}. We first
recall, in Section~\ref{sec:synthesis_rvi}, how to synthesize a controller for System~\eqref{eq:sys}, as well as bounds in the probability of satisfying the specification, through robust value iteration on a sound abstraction of the system. Section~\ref{sec:abstraction_refinement} then introduces an abstraction-refinement algorithm
that progressively reduces the uncertainty of the
abstract model by refining the partition of the state space
and increasing the number of data samples. Section~\ref{sec:optimality} then shows that, by doing so in a coordinated way, the algorithm is asymptotically optimal, and solves Problem~\ref{prob:problem} in finite time. Finally, in Section~\ref{sec:dedicated_rvi}, we derive a tailored algorithm for robust value iteration on ISMDPs, which exploits the structure of the abstraction to ensure efficiency.

\subsection{Control Synthesis via Robust Value Iteration}
\label{sec:synthesis_rvi}

We first describe how to, given an \LTLf specification $\varphi$ and a time horizon $T\in\naturals$, synthesize a controller for System~\eqref{eq:sys} through a general UMDP abstraction $\U$ of the system. This method relies on synthesizing a strategy for the UMDP abstraction, which is a well-known synthesis procedure \cite{iyengar2005robust,wolff2012robust}. For this reason, here we do not describe it in detail. Instead, for the sake of completeness, we leave the rigorous reasoning to the appendix.

Strategy synthesis for a UMDP against an \LTLf specification seeks a strategy that maximizes the probability that the paths of the UMDP satisfy the task under an adversarial choice of the transition probabilities. Given a UMDP $\Ucal$, an \LTLf specification $\varphi$ and a time horizon $T$, the procedure has three phases. First, it obtains a \emph{deterministic finite automaton} (DFA) $\Acal^\varphi$ that captures the language of $\varphi$. Second, it takes the product of $\Ucal$ with $\Acal^\varphi$, which results in the UMDP $\Ucal^\varphi = \Ucal\otimes \Acal^\varphi$. The product UMDP evolves according to the joint transitions of $\Ucal$ and $\Acal^\varphi$, thus representing the dynamics of the UMDP as well as its progress related to satisfying $\varphi$. Finally, a robust reachability problem is solved on the product via robust value iteration, which computes a strategy and bounds in the satisfaction probability for the product.

Once a strategy and bounds have been obtained for the product UMDP, they are refined into a controller $\pi$ for  System~\eqref{eq:sys} and bounds $\underline p_T, \overline p_T$ on the probability that the closed-loop system satisfies the specification, i.e., $\mathrm{Pr}_{x_0}^{\pi}[\varphi, T] \in [\underline p_T(x_0), \overline p_T(x_0)]$ for all $x_0 \in X$. Furthermore, these are also sound bounds on the optimal satisfaction probability $\mathrm{Pr}_{x_0}^{*}[\varphi, T]$ \cite{skovbekk2021formal}. Correctness of the obtained controller and bounds follows from soundness of the UMDP abstraction. 

In the following section we propose a dedicated robust value iteration algorithm for ISMDPS, which enables efficient control synthesis.

\subsection{Dedicated Robust Value Iteration Algorithm for ISMDPs}
\label{sec:dedicated_rvi}

We conclude this section by providing an efficient robust value iteration algorithm for ISMDPs. We highlight that solving the inner optimization problems appearing in
Equations.~\eqref{eq:rvi_lower} and
\eqref{eq:rvi_upper}, i.e., the optimization problems over $P \in \Pcal_{s,a}$, directly, may be computationally expensive. In order to mitigate this issue, we exploit the
structure of these ambiguity sets to reformulate the inner problems into a form that is easier to solve.. The following theorem formalizes
this reformulation for the case of a minimization over $\Pcal_{s,a}$. The maximization problem admits a similar reformulation.
\begin{theorem}[Inner Minimization for ISMDPs]
\label{thm:rvi_ismdp}
Consider a product ISMDP $\Ucal^\varphi$ as per Definition~\ref{def:product} and the minimization problem in \eqref{eq:rvi_lower} for some $k\le T$, $s\in S_\safe$, $z\in Z$ and $a\in A$. Let $\underline v_{k,z} := \underline v_k(\cdot, \delta(z, L(\cdot)))$. Then, it holds that 
\begin{align}
\label{eq:mdp_ust_cost}
\min_{P \in\Pcal_{s,a}} \sum_{s'\in S} \underline v_{k,z}(s') P(s') = \min_{P^Q \in \Pcal_{s,a}^Q} \sum_{q\in Q} P(q) \min_{s' \in q} \underline v_{k,z}(s').
\end{align}
\end{theorem}
\begin{proof}{Proof.}
    Let $s\in S_\safe$ and $a\in A$. By the structure of $\Pcal_{s,a}$ in \eqref{eq:Gamma_ismdp}, the inner problem in Equation~\eqref{eq:rvi_lower} is equivalent to
    \begin{align*}
    \min_{P^Q\in \Pcal_{s,a}^Q,\condprob \in \Theta_{s,a}} \sum_{q \in Q} \sum_{s' \in  q} \condprob(s' \mid q) P^Q(q) \underline v_{k,z}(s')
    \end{align*}
    Let $P^Q \in \Pcal_{s,a}^Q$. Then, by \cite{gracia2025beyond}[Theorem 5],
    \begin{align*}
    \min_{\condprob \in \Theta_{s,a}} \sum_{q \in Q} \sum_{s' \in q} \condprob(s' \mid q) P^Q(q)  \underline v_{k,z}(s')
    =\sum_{q \in Q} P^Q(q) \min_{s' \in  q} \underline v_{k,z}(s').
\end{align*}
Taking the minimum over $P^Q \in \Pcal_{s,a}^Q$ yields the desired result.
\end{proof}

\begin{remark}
Theorem~\ref{thm:rvi_ismdp} shows that, despite an ISMDP having an additional source of ambiguity when compared to SMDPs, namely, the uncertainty over $P_{s,a}^Q\in \Pcal_{s,a}^Q$, this minimization is decoupled from the minimization over the conditional probability distributions assigned to each cluster (see Definition~\ref{def:ismdp}). Consequently, we can evaluate the inner minimization in two steps. First, we compute the
minimum value over
the states belonging to each cluster.
Second, the resulting cluster values
are used to solve a linear program over an interval-constrained ambiguity set, which admits the efficient \emph{$O$-maximization} algorithm for robust value iteration on IMDPs \cite{givan2000bounded}.
\end{remark}
Leveraging the previous discussion, we propose Algorithm~\ref{alg:inner_min} to efficiently solve every robust value iteration step.
\begin{algorithm}[t]\small
\caption{One Step of RVI on ISMDPs}
\label{alg:inner_min}
\begin{algorithmic}
    \Require $\Ucal^\ismdp,\Acal^\varphi, s\in S, z\in Z, A, \underline v_{k,z}$
    \Ensure $\underline v_{k+1,z}$
    \Comment{Find minimum value for each cluster}
    \For{$s\in S,z\in Z$}
    \State $\underline v_{k,z} \gets \underline v_k(\cdot,\delta(z,L(\cdot)))$
    \For{$q \in Q^\ismdp$}
    \State $\underline V(q) \gets \min\{\underline v_{k,z}(s') : s' \in q\}$
    \EndFor
    \For{$a \in A$}
    \State $v_{k+1,z,a}(s,z) \gets$ \Comment{Solve $O$-maximization algorithm for IMDPs with value function $\underline V$ and interval ambiguity set $\Pcal_{s,a}^Q$}
    \State $\underline v_{k+1,z}(s,z) \gets \max\{\underline v_{k+1,z,a}(s,z) : a\in A\}$
    \EndFor
    \EndFor
\end{algorithmic}
\end{algorithm}

\subsection{Abstraction-Refinement Algorithm}
\label{sec:abstraction_refinement}

In the previous section, we described a synthesis method that, leveraging a sound abstraction of System~\eqref{eq:sys}, obtains a controller $\pi$ along with sound bounds in the probability that the closed-loop satisfies $\varphi$ under $T$ time steps. Furthermore, it showed that the optimal satisfaction probability $\mathrm{Pr}_{x_0}^{*}[\varphi, T]$ is also guaranteed to be within the bounds. In consequence, the gap between the pessimistic and optimistic value functions, provides a certificate of near-optimality: if this
gap is smaller than a prescribed tolerance
$\varepsilon$, then the synthesized controller is
$\varepsilon$-optimal.

In order to reduce the near-optimality gap, some works refine the state-space partition and/or gather more data. However, as shown in \cite{Gracia:L4DC:2025}, if this is not done in a coordinated way, the gap can even widen. In this section, we focus on the problem of asymptotic optimality, i.e., driving the near-optimality gap to zero, ensuring attaining, in finite time, any prescribed tolerance $\varepsilon>0$.

We begin by formally defining asymptotic optimality of an abstraction - refinement procedure.
\begin{definition}[Asymptotic Optimality]
    Consider system $\mathcal{S}$, an \LTLf formula $\varphi$, a time horizon $T\in\naturals$ and an abstraction procedure $\mathrm{Abs}_\mathbb{U}$. Let $\eta \equiv (\eta_i)_{i\in\naturals}$ with $\eta_i >0$ and $\eta_i \to 0$ be a sequence of partition sizes. For each $i\in\naturals$, let $\Ucal^{\eta_i}:= \mathrm{Abs}_\mathbb{U}(\eta_i)$ be a sound abstraction of System~\eqref{eq:sys} and denote by $\underline p^i_T$ and $\overline p^i_T$ and $\pi^i$ be the outcomes of control synthesis on $\Ucal^{\eta_i}$ as described in Section~\ref{sec:synthesis_rvi}. We say that the abstraction-refinement procedure $(\mathrm{Abs}_\mathbb{U}, \eta)$ is asymptotically optimal w.r.t. $\varphi$ and $T$ if $P_{x_0}^{\pi^i}[\varphi, T]$, $\underline p_T^i(s_0)$, and $\overline p_T^i(s_0)$ with $s_0 = \rho^{\eta_i}(x_0)$ converge to $P_{x_0}^*[\varphi, T]$ as $i\to\infty$ and uniformly on 
    $x_0\in X$.
\end{definition}

We present our abstraction-refinement algorithm in Algorithm~\ref{alg:algo}, which as we prove later, guarantees asymptotic optimality. This algorithm iteratively computes and refines sound ISMDP abstractions of System~\eqref{eq:sys}. At each iteration, the algorithm runs robust value iteration on the abstraction and, if the near-optimality gap is less than a prespecified threshold $\varepsilon$, it terminates. If not, it refines the state-space partition and gathers data in a coordinated way. The latter is key for asymptotic optimality.
%
\setlength{\textfloatsep}{6pt} 
\begin{algorithm}[t]\small
\caption{ISMDP $\varepsilon$-Optimal Control with confidence $1-\beta$}
\label{alg:algo}
\begin{algorithmic}[1]
    \Require $X, A, \varphi, T, \varepsilon,\beta, \mathrm{Abs}_\ismdp, \mathrm{Sim}, (\eta_i)_{i\in \naturals}, $ such that $\eta_i > 0$, $\eta_i > \eta_{i+1}$ and $\lim_{i\to \infty} \eta_i = 0$
    \Ensure $\varepsilon$-optimal controller $\pi^\varepsilon$ and bounds $\underline p_T^\varepsilon, \overline p_T^\varepsilon$
    \State $i \gets 0$
    \While{$\top$}
    \State $i \gets i+1$
    \State $\epsilon_i \gets$ Eq.~\eqref{eq:eps_i}; $N_i \gets$ Eq.~\eqref{eq:N_i}; $\beta_i \gets 6\beta/(\pi i)^2$
    \For{$s\in S, a\in A$}
    \State $D^{(i)}_{s,a} \gets$ $N_i$ samples from $\mathrm{Sim}(s,a)$
    \EndFor
    \State $\Ucal_i \gets \mathrm{Abs}_\ismdp(\eta_i, D^{(i)}, \epsilon_i)$
    \State Obtain $\underline p_T^i, \overline p_T^i$ and $\sigma^i$ via robust value iteration on $\U_i$
    \If{$\max\{\overline p_T^i(x) - \underline p_T^i(x) \mid x\in X\} < \varepsilon$}
    \State $(\underline p^\varepsilon, \overline p^\varepsilon, \pi^\varepsilon) \gets$ Refine $\underline p_T^i, \overline p_T^i, \sigma^i$ to $X$
    \State \Return $\underline p_T^\varepsilon, \overline p_T^\varepsilon, \pi^\varepsilon$
    \EndIf
    \EndWhile
\end{algorithmic}
\end{algorithm}
%

\subsection{Optimality Analysis}
\label{sec:optimality}

We next establish the conditions for asymptotic optimality of Algorithm~\ref{alg:algo}. The key requirement is that the ambiguity
sets of the ISMDP vanish as the
partition is refined and the number of observations
increases. This condition is referred to as \emph{vanishing ambiguity}.

As mentioned in Section~\ref{sec:abstraction}, the discretization error incurred when constructing the ISMDP abstraction is partially accounted in the definition of its clusters, which are obtained by leveraging Lipschitz continuity of $f$. The following lemma establishes a uniform bound on the diameter of the clusters of the ISMDP abstraction as a function of the partition parameter $\eta$. Such a bound vanishes as $\eta\to 0$, which means that refining the partition progressively eliminates the effect of the discretization error. This result, which is formalized in Lemma~\ref{lemma:partition_ismdp}, follows from the properties of
the clusters and the partition used to construct the ISMDP.
\begin{lemma}
\label{lemma:partition_ismdp}
    Let $\Ucal^\eta = (S^\eta,A,\Pcal^\eta,\AP,L)$ be an ISMDP abstraction of System~\eqref{eq:sys}, with state-space partition $B^\eta$ of size $\eta>0$. Let $q_s\in Q^\eta$ be the cluster  associated with state $s\in S^\eta$. Then, $\mathrm{diam}(q_s)
    \leq(2L+4)\eta$.
\end{lemma}
\begin{proof}
    For $b\in B^\eta$, let $s_b$ denote its representative point. Let $s_{b'}\in q_{s_b}$. By definition of the clusters in $Q$, the sets $B^\eta$ and $S^\eta$, and the triangle inequality, it holds that $\|s_b-s_{b'}\| \le  \eta
    + Lr +\eta
    \leq(L+2)\eta$. Note that this result holds even when either (or both) $b$ and $b'$ are unbounded regions, due to their specific properties as per Definition ~\ref{def:partition_ismdp}. 
    Therefore, $\mathrm{diam}(q_{s_b})\le (2L+4)\eta$. 
\end{proof}
Lemma~\ref{lemma:partition_ismdp} alone
does not imply that the ambiguity sets of the
ISMDP become arbitrarily small, since the
probabilities assigned to the clusters are
themselves uncertain. This uncertainty comes from learning the sets $\Pcal_{s,a}^Q$ from data. Leveraging Lemma~\ref{lemma:partition_ismdp}, the following theorem quantifies and uniformly bounds the ambiguity in the transitions of the ISMDP in terms of the partition size, the number of
abstract states, and the statistical estimation
accuracy $\epsilon$ (see Definition~\ref{def:ismdp_abstraction}).
\begin{theorem}[Ambiguity Diameter]
\label{thm:ambiguity_diam}
    Let $\epsilon \in (0,1)$, $\eta>0$ and $\Ucal$ 
    be an ISMDP abstraction of System~\eqref{eq:sys} as per Definition~\ref{def:ismdp_abstraction} with partition size $\eta$. Let $\phi(\Ucal)$ 
    denote the ambiguity diameter of $\Ucal$, i.e., the maximum diameter of its ambiguity sets $\Pcal_{s,a}$ when quantified via the Wasserstein distance \cite{gracia:Onoptimality}. Then, for $\eta$ small enough, 
    $\phi(\Ucal) \le \mathrm{diam}(S) |S|\epsilon + 2(L+2)\eta$.
\end{theorem}
\begin{proof}{Proof:}
Pick $s\in S$ $a\in A$ and $P_1, P_2 \in \Pcal_{s,a}$ which, by Definition~\ref{def:ismdp}, correspond to the distributions $P_1^Q,P_2^Q \in \Pcal_{s,a}^Q$ and to the sets of conditional distributions $\condprob_1 = (\condprob_1(\cdot \mid q))_{q\in Q}, \condprob_2 = (\condprob_2(\cdot \mid q))_{q\in Q}$. Define $P_3\in \Pcal_{s,a}$ as
\begin{align*}
    P_3(s') := \sum_{q\in Q} \condprob_2(s'\mid q) P_1^Q(q)
\end{align*}
for all $s'\in S$. Next, write $\W(P_1,P_2) \le \W(P_1,P_3) + \W(P_3,P_2)$ and note that $P_1,P_3 \in \Pcal_{s,a}^\smdp(P^Q_1)$, where the latter denotes the transition set of the SMDP obtained by fixing $P^Q_1 \in \Pcal_{s,a}^Q$ in $\U^\ismdp$. Hence, by \cite{gracia:Onoptimality}[Proof of Theorem 2] and Lemma~\ref{lemma:partition_ismdp}, it follows that 
\begin{align*}
    &\W(P_1,P_3) \le \max_{s_1, s_2 \in q,\land  q\in Q} \|s_1 - s_2\|\\
    &\le \max_{s\in S} \mathrm{diam}(\rho^{-\eta}(s) \oplus \Bcal(0, L\eta)) + 2\eta
    \le 2(L + 2)\eta.
\end{align*}
Next, we bound $\W(P_3,P_2)$. By \cite{gibbs2002choosing}[Theorem 4],
\begin{align*}
    &\W(P_3,P_2) \le \mathrm{diam}(S) \mathrm{TV}(P_3,P_2)
    \le \frac{\mathrm{diam}(S)}{2}\sum_{s'\in S} |P_3(s')-P_2(s')|
    \end{align*}
    \begin{align*}
    &\le \frac{\mathrm{diam}(S)}{2}\sum_{s'\in S} \left|\sum_{q\in Q}\condprob_2(s'\mid q) (P^Q_1(q)-P_2^Q(q))\right|\\
    &\le \frac{\mathrm{diam}(S)}{2} \sum_{q\in Q} | P^Q_1(q)-P^Q_2(q)|
    \le \frac{\mathrm{diam}(S)}{2} \!\! \sum_{q\in Q} \!\! |P_1^Q(q) - P_2^Q(q)|\\
    &\le \mathrm{diam}(S)|S| \epsilon.
\end{align*}
Putting the previous results together we obtain $\W(P_1, P_2) \le$\\ $\mathrm{diam}(S) |S|\epsilon + 2(L+2)\eta$. As this holds for all $P_1,P_2 \in \Pcal_{s,a}$, $s\in S$ and $a\in A$, we obtain $\phi(\eta) \le \mathrm{diam}(S) |S|\epsilon + 2(L+2)\eta$. 
%
\end{proof}

Theorem~\ref{thm:ambiguity_diam} quantifies how the
two sources of uncertainty contribute to the
ambiguity in the transitions of the ISMDP. We highlight that, while the term $(2L+4)\eta$ vanishes as the partition is refined, the term $\mathrm{diam}(S)(|S|+1)\epsilon$ actually grows with $\eta$, as  a bigger $\eta$ implies that the size of $S$ increases. Surprisingly, this leads to a more conservative abstraction and poorer synthesis results, which is also observed in~\cite{Gracia:L4DC:2025}. Nevertheless, Theorem~\ref{thm:ambiguity_diam} also reveals that, if $\epsilon$ and $\eta$ are reduced in a coordinated way, where reducing $\epsilon$ implies increasing the size of the sampled datasets, then the ambiguity in the ISMDP may vanish. 

Next, we introduce two formal definitions that we use in the subsequent theorems.
\begin{definition}[Abstraction-Refinement Procedure]
\label{def:abs_ref_pair}
    We let $\mathrm{Abs}_\mathbb{U}$ denote an \emph{abstraction procedure} that, given $\eta >0$, returns a sound UMDP abstraction $\mathrm{Abs}_\mathbb{U}(\eta) = \Ucal^\eta = (S^\eta,A,\Pcal^\eta,\AP,L)$ of System~\eqref{eq:sys} belonging to the UMDP class $\mathbb{U}$ (e.g., the ISMDP class). Let $\eta \equiv (\eta_i)_{i\in\naturals}$, with $\eta>0$ and $\eta_i\to 0$, be a sequence of shrinking partition sizes. We denote the pair $(\mathrm{Abs}_\mathbb{U},\eta)$ an \emph{abstraction-refinement procedure}.
\end{definition}

As we establish next, vanishing ambiguity and soundness are
sufficient conditions for asymptotic
optimality of an ISMDP abstraction-refinement procedure.
\begin{theorem}
\label{thm:asymptotic_optimality_noconfidence}
    Consider system $\mathcal{S}$, an \LTLf formula $\varphi$, a time horizon $T\in\naturals$ and a sequence of partition sizes $\eta \equiv (\eta_i)_{i\in\naturals}$ with $\eta_i >0$ and $\eta_i \to 0$. Let $\mathrm{Abs}_\ismdp$ be the abstraction procedure that returns, for each $\eta_i$, the ISMDP $\Ucal^{\eta_i} = (S^{\eta_i},A,\Pcal^{\eta_i},\mathrm{AP}, L
    ) = \mathrm{Abs}_\mathbb{U}(\eta_i)$ as per Definition~\ref{def:ismdp_abstraction}. Assume that each $\Ucal^{\eta_i}$ is a sound abstraction of System~\eqref{eq:sys}. If $\lim_{i\to \infty} \phi(\Ucal^{\eta_i}) = 0$, then, the abstraction-refinement procedure $(\mathrm{Abs}_\ismdp, \eta)$ is asymptotically optimal w.r.t. $\varphi$ and $T$.
\end{theorem}
The proof, provided in the Appendix, is very similar to that of \cite{gracia2026optimality}[Theorem 1]. The main differences are that: (i) we only need to prove that the ambiguity of the abstraction process vanishes along the given sequence of partition sizes; and (ii) \cite{gracia2026optimality} assumes that the distribution of the successor state has bounded support.

Although Theorem~\ref{thm:asymptotic_optimality_noconfidence} ensures asymptotic optimality of a given abstraction-refinement procedure, it relies on computing a sequence of sound ISMDP abstractions. However, Theorem~\ref{thm:soundness} only ensures that our ISMDP abstraction procedure returns abstractions that are sound with high confidence. Furthermore, the theorem also assumes that the ambiguities of the ISMDP abstractions in the constructed sequence vanish in the limit.

In the following theorem, we put together the results of Theorems~\ref{thm:soundness} and \ref{thm:asymptotic_optimality_noconfidence}, and Lemma~\ref{lemma:partition_ismdp}, to show that Algorithm~\ref{alg:algo} defines an abstraction-refinement procedure that is asymptotically optimal with high confidence. We also show that the algorithm enjoys completeness guarantees with high confidence. 
\begin{theorem}[Asymptotic Optimality]
\label{thm:asymptotic_optimality}
    Let $\varphi$ be an \LTLf formula, $T\in\naturals$ be a time horizon. Let $\eta \equiv (\eta_i)_{i\in \naturals}$ be a sequence of partition sizes such that $\eta_i > 0$, $\eta_i > \eta_{i+1}$ and $\lim_{i\to \infty} \eta_i = 0$. Let $\beta \in (0,1)$ and $\alpha:[0,\infty)\to[0,\infty)$ be a continuous function with $\alpha(y) = 0 \iff y=0$. For each $i\in \naturals$, let $\beta_i := 6\beta/(\pi i)^2$ and
    \begin{align}
        \label{eq:eps_i} \epsilon_i &:= \min\left\{1, \frac{\alpha(\eta_i)}{|S^{\eta_i}|}\right\}\\
        \label{eq:N_i} N_i &:= \Bigg\lceil \frac{1}{2\epsilon_i^2} \log\left(\frac{4|S^{\eta_i}|^2|A|}{\beta_i}\right)\Bigg\rceil. 
    \end{align}
     Let $\mathrm{Abs}_\ismdp$ be the abstraction procedure that, for each partition size $\eta_i,\epsilon_i$ and dataset $D^{(i)}$, returns the ISMDP abstraction $\Ucal_i := \mathrm{Abs}_\ismdp U(\eta_i, D^{(i)}, \epsilon_i)$ of System~\eqref{eq:sys} as per Definition~\ref{def:ismdp}. Then, $\lim_{i \to \infty}$ $\phi(\Ucal_i) = 0$ and, with confidence at least $1-\beta$,
\begin{itemize}
    \item The abstraction-refinement procedure $(\mathrm{Abs}_\ismdp, \eta)$ is asymptotically optimal,
    \item Algorithm~\ref{alg:algo} and $\mathrm{Abs}_\ismdp$ solve Problem~\ref{prob:problem} in finite time.
\end{itemize}
\end{theorem}
\begin{proof}{Proof:}
    Plugging the expressions for $N_i,\epsilon_i$ and $\beta_i$ in the upper bound on $\phi(\Ucal_i)$ given in Theorem~\ref{thm:ambiguity_diam}, it is evident that $\lim_{i\to \infty} \phi(\Ucal_i) = 0$. Let $(\underline p_T^i, \overline p_T^i,\pi^i)$ denote the outcomes of running robust value iteration on $\U_i$ as per Proposition~\ref{prop:RVI}. Next, assume that $\U_1, \U_2,\dots$ are all sound abstractions of System~\eqref{eq:sys}. Proposition~\ref{prop:RVI} then ensures that
    \begin{align*}
        \mathrm{Pr}_{x_0}^{\pi^i}[\varphi, T], \mathrm{Pr}_{x_0}^{*}[\varphi, T] \in [\underline p_T^i(s_0), \overline p_T^i(s_0)],\;\text{s.t.}\; s_0 = \rho^{\eta_i}(x_0),
    \end{align*}
    for all $x_0\in X$ and $i\in\naturals$. 
    By Theorem~\ref{thm:asymptotic_optimality_noconfidence} and the fact that $\phi(\Ucal_i) \to 0$, it follows that the abstraction-refinement procedure $(\mathrm{Abs}, \eta)$ is asymptotically optimal. Since $\lim_{i\to\infty}\max\{\overline p_T^i(x) - \underline p_T^i(x) : x\in X\} = 0$, Algorithm~\ref{alg:algo} terminates in finite time for some iteration number $i_\varepsilon$. Let $\underline p^\varepsilon_T,\overline p^\varepsilon_T$ and $\pi^\varepsilon$ be the outputs of Algorithm~\ref{alg:algo}, at iteration $i_\varepsilon$. Being sound bounds on the probability of satisfying $\varphi$ within $T$ time steps, they guarantee that $\pi^\varepsilon$ is an $\varepsilon$-optimal policy. By, Theorem~\ref{thm:soundness}, each $\Ucal_i$ is a sound abstraction of System~\eqref{eq:sys} with confidence at least $1-\beta_i$. By an union bound, the overall confidence of $\U_1, \U_2,\dots$ being all sound abstractions of System~\eqref{eq:sys} is at least $1-\sum_{i\in\naturals} \beta_i = 1-\beta$. Then, the aforementioned results regarding finite-time termination, asymptotic optimality and soundness of $(\underline p^\varepsilon_T, \overline p^\varepsilon_T, \pi^\varepsilon)$ also hold with the same confidence. Therefore Algorithm~\ref{alg:algo} solves Problem~\ref{prob:problem}. This concludes the proof.
\end{proof}

As Theorem~\ref{thm:asymptotic_optimality} shows, Algorithm~\ref{alg:algo} gathers datasets whose size $N_i$ is an appropriate function of the partition parameter $\eta_i$. By Theorem~\ref{thm:ambiguity_diam}, this coordination between partition-refinement and data-gathering ensures that the ambiguity of the ISMDP abstractions in the sequence generated by Algorithm~\ref{alg:algo} vanishes in the limit. Additionally, the algorithm also lets the confidence parameter be an appropriately decreasing function of the iteration number. By allocating a bigger confidence to later iterations, the obtained sequence of ISMDP abstractions is sound with a joint high probability. This last result ensures asymptotic optimality and therefore completeness, and soundness of the ISMDP being evaluated at the terminating iteration. Since the entire sequence is sound with high confidence, the output of the algorithm is also correct with the same confidence, thus solving Problem~\ref{prob:problem}.

\begin{remark}
    \label{rem:clopper_pearson}
Algorithm~\ref{alg:algo} in tandem with our ISMDP abstractions ensures asymptotic optimality and completeness for a specific relationship between the partition parameter $\eta_i$ and the sample set size $N_i$ (see Equations~\eqref{eq:eps_i} and \eqref{eq:N_i}). Despite this relationship being useful to prove the claims in Theorem~\ref{thm:asymptotic_optimality}, the number of samples dictated by Equation~\eqref{eq:N_i} is not practical. The main reason is that the expression was derived using Hoeffding's inequality, which in practical cases leads to more conservative bounds than, e.g., the \emph{Clopper-Pearson confidence interval}. In turn, the latter is a data-dependent bound that does not enable providing a statement of optimality like Theorem~\ref{thm:asymptotic_optimality}. For this reason, we consider the results of the aforementioned theorem as proof that ISMDPs are the right abstraction choice for our setting, as an appropriate ISMDP-reliant abstraction-refinement procedure ensures asymptotic optimality. In practice, however, one can leverage the Clopper-Pearson confidence interval to construct the ISMDP, and hand-design the refinement procedure.
\end{remark}

\section{Case Studies}
\label{sec:case_studies}

We evaluate our abstraction-refinement framework through two numerical benchmarks, namely, a $1$D Temperature regulation problem and a $2$D unicycle case study, both with a reach-avoid objective $\varphi := \Diamond \mathrm{Goal}\land \square (\neg \unsafe)$. We compare the performance of our ISMDP abstractions with state-of-the-art IMDP ones
\cite{nazeri2025data}, and evaluate whether or not abstraction refinement on these models enables attaining a tight near-optimality gap $\varepsilon>0$. We set $\beta = 10^{-9}$ in all experiments, which implies a confidence level of $1-10^{-9}$.

As discussed in Remark~\ref{rem:clopper_pearson}, we make use of the Clopper-Pearson confidence interval in order to construct the abstractions, ensuring their soundness but incurring less conservatism than using Hoeffding's inequality. We also adopt the support estimation methodology described in Remark~\ref{rem:support}. In order to provide a fair comparison, we also adopt these techniques in the IMDP-based approach.

The first case study is a Temperature regulation benchmark, in which the goal is to drive the temperature of a room to the range $r_\mathrm{goal} = [20.25, 20.75]$, without leaving the safe range $S_\safe = [19,22]$. We set the time horizon to $T=100$ and pick a near-optimality threshold of $\varepsilon = 0.08$
. The control input is binary, representing whether or not a heather is ON. 

\begin{figure}[t]
    \centering
    \begin{subfigure}{0.49\linewidth}
        \centering
        \includegraphics[width=\linewidth]{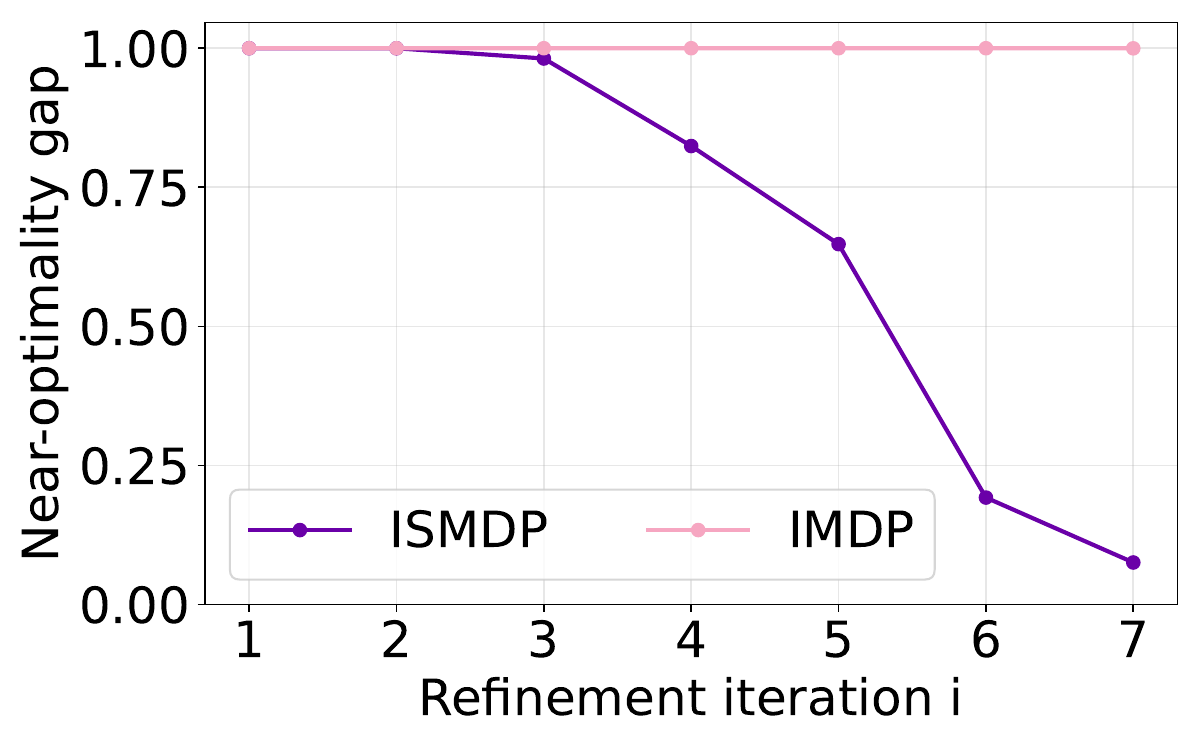}
    \end{subfigure}
    \hfill
    \begin{subfigure}{0.49\linewidth}
        \centering
        \includegraphics[width=\linewidth]{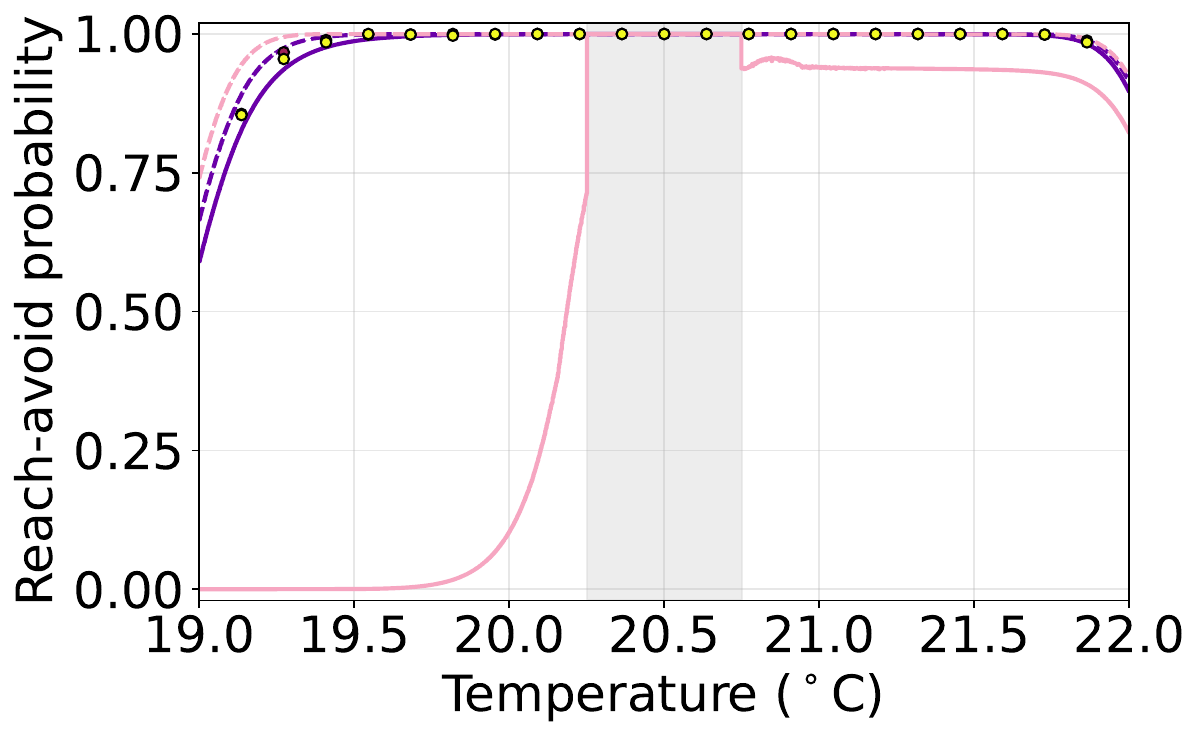}
    \end{subfigure}
    \caption{Temperature regulation results. (Left) plot of the near-optimality gap $\mathrm{gap}_i := \max\{\overline p_T^{\eta_i}(x_0)-\underline p_T^{\eta_i}(x_0) : x_0 \in X\}$ as a function of abstraction-refinement iterations. (Right) Probability of satisfying $\varphi$ as a function of the initial state for $i=7$. Bold lines are lower bounds, i.e. $\underline p_T^{\eta_i,\ismdp}$, whereas dashed ones are upper bounds. The circles are empirical reach-avoid probabilities: yellow for IMDP and  raspberry for ISMDPs
    .}
\label{fig:comparison}
\end{figure}

Figure~\ref{fig:comparison} shows a comparison of ISMDP and IMDP-based abstraction refinement, where, at each iteration, the partition is refined and more data is gathered. Despite being a $1$D benchmark, we highlight the challenge it represents; note that, even after $7$ refinement iterations, resulting in abstractions with $2k$ states and obtained using $N_7 = 10^6$ samples, the IMDP-based approach is unable to obtain a tight near-optimality gap. On the other hand, our ISMDP-based approach synthesizes an $\varepsilon$-optimal controller after $7$ refinements. Also, Figure~\ref{fig:comparison} shows the empirical satisfaction probability obtained through $1000$ Monte-Carlo simulations of the system under the synthesized controller, which we plot for different initial conditions. All empirical estimates are within the theoretical bounds.

\begin{figure}[h]
    \centering

    \begin{subfigure}{0.49\linewidth}
        \centering
        \includegraphics[width=\linewidth]{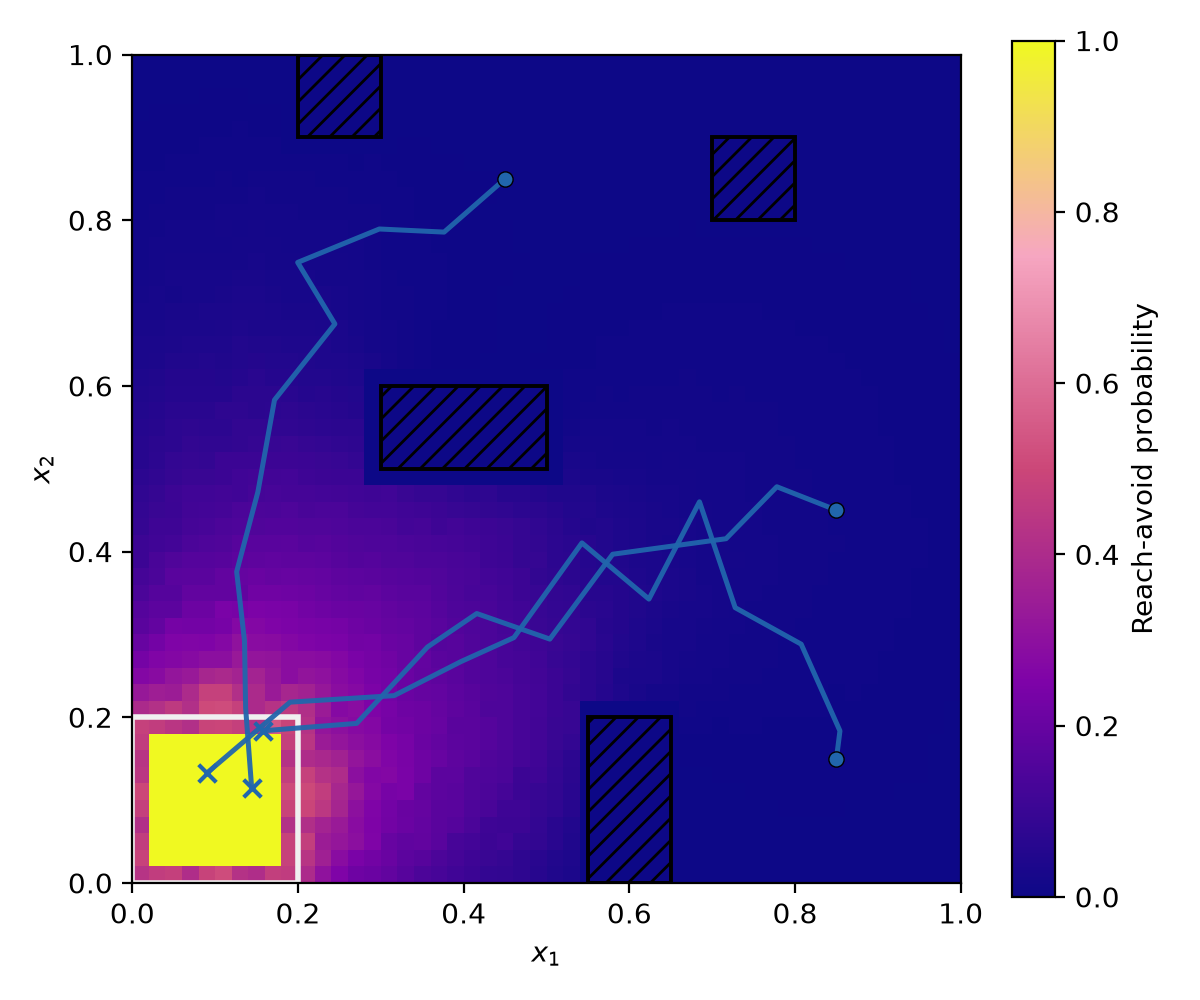}
        \caption{ISMDP coarse}
    \end{subfigure}
    \begin{subfigure}{0.49\linewidth}
        \centering
        \includegraphics[width=\linewidth]{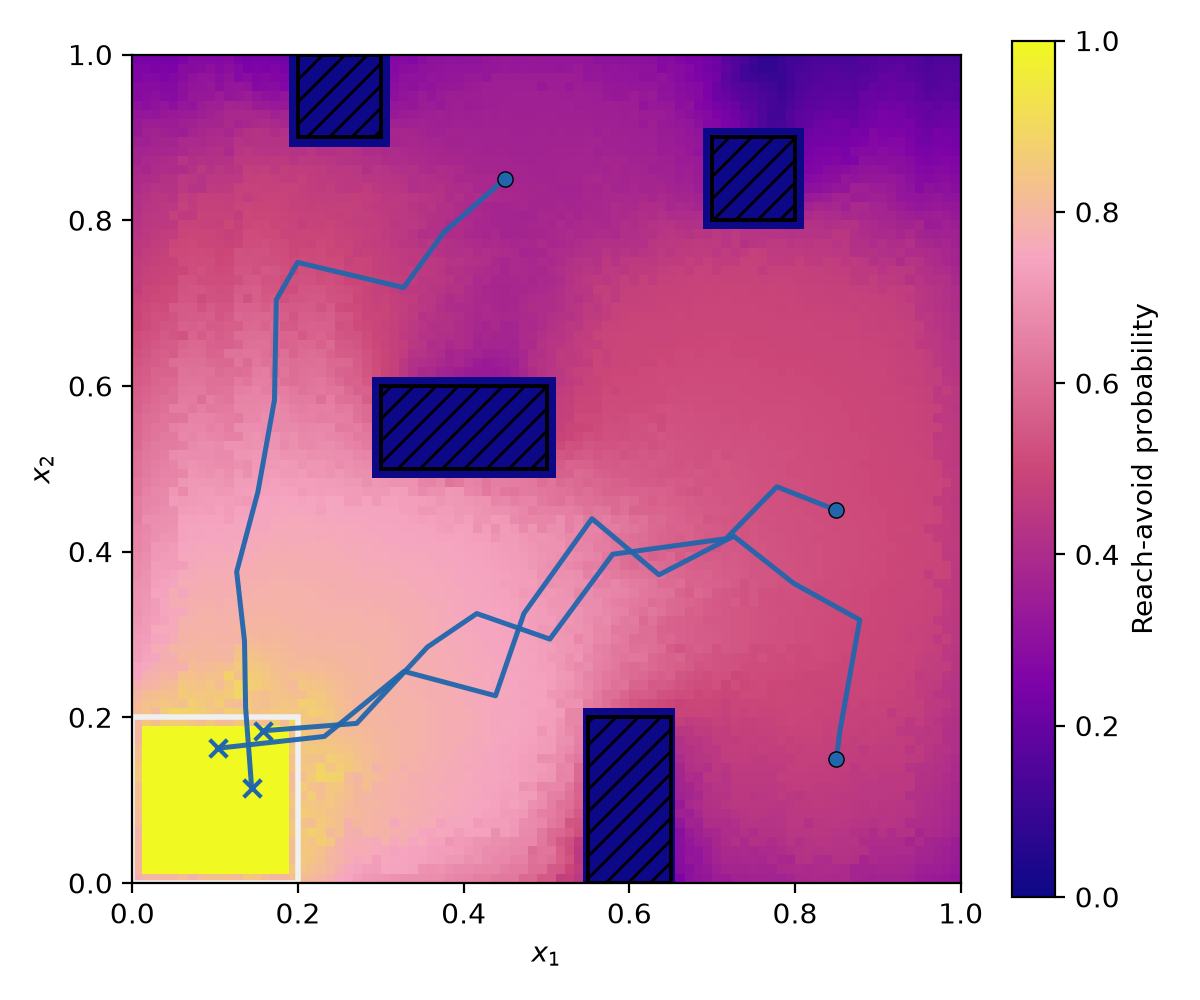}
        \caption{ISMDP fine}
    \end{subfigure}

    \begin{subfigure}{0.49\linewidth}
        \centering
        \includegraphics[width=\linewidth]{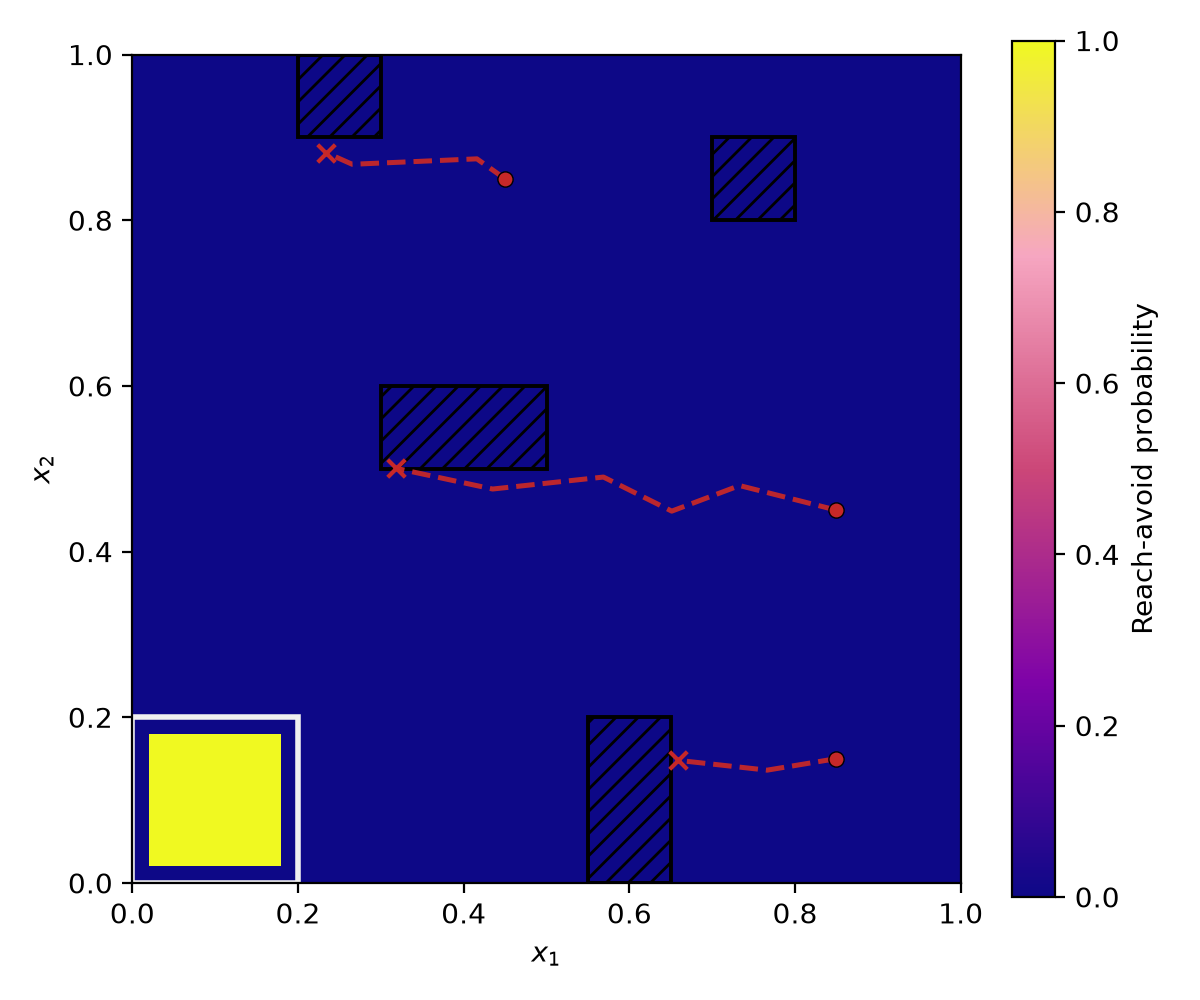}
        \caption{IMDP coarse}
    \end{subfigure}
    \begin{subfigure}{0.49\linewidth}
        \centering
        \includegraphics[width=\linewidth]{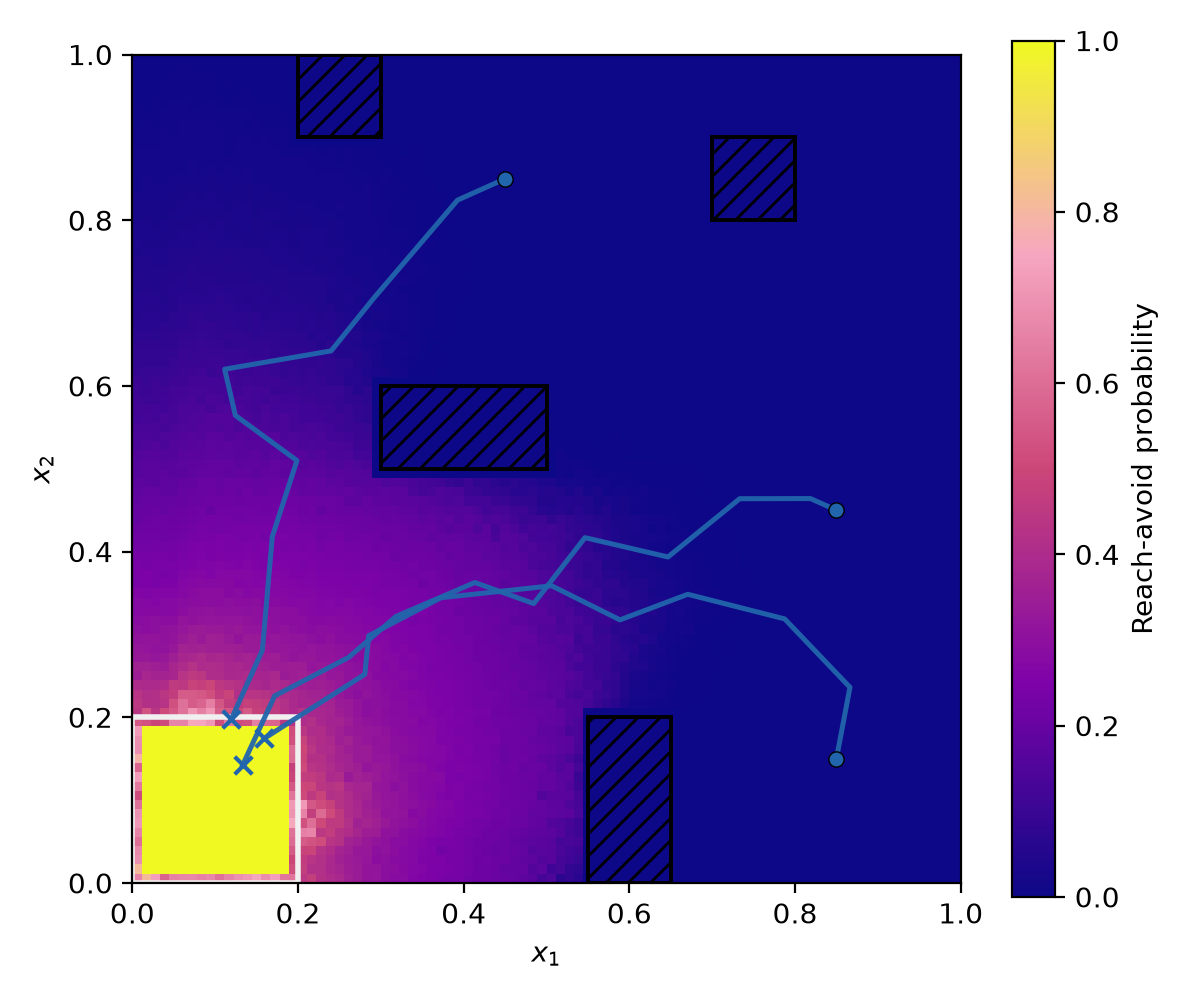}
        \caption{IMDP fine}
    \end{subfigure}
    \caption{$2$D case study. Lower bound in the probability of satisfying $\varphi$ within $T = 100$ steps. The blue lines are Monte Carlo simulations that satisfy $\varphi$, while the red ones are those that do not.} 
    \label{fig:2d}
    \vspace{-4mm}
\end{figure}

The second benchmark is a $2$D model of a unicycle, where the goal is to reach the bottom-left corner while avoiding the obstacles (dark regions) and remaining within $S_\safe = [0,1]^2$. The control input is the heading angle of the unicycle, which takes $8$ values in the range $[-\pi,\pi]$. Figure~\ref{fig:2d} shows the results of our approach and compares them with an IMDP-based approach. The figure displays the lower bound in the probability of satisfying $\varphi$ under $T=100$ time steps for both approaches and for two different refinement iterations: a coarse one, $(\eta_1,N_1) = (50, 2000)$ and a fine one $(\eta_2,N_2) = (90, 10000)$. The results show that ISMDPs achieve meaningful lower bounds in the satisfaction probability, whereas IMDPs do not.

\vspace{-2mm}

\section{Conclusion}
In this work, we introduced ISMDPs for data-driven abstractions of unknown stochastic systems. We showed that this class of UMDPs provides guarantees not only of correctness, but also of asymptotically optimal controller synthesis. Our empirical evaluations illustrate these advantages of ISMDP abstractions, especially against state-of-the-art IMDP abstraction methods.




\bibliographystyle{acm}
\bibliography{Ref}

\appendix

\section{Details on Abstraction-Based Control Synthesis}
\label{sec:rvi}

In this section, we formalize the control synthesis process described in Section~\ref{sec:synthesis_rvi}, and characterize the properties of its outputs.

We begin by considering a sound UMDP abstraction $\Ucal$ of System~\eqref{eq:sys}. Leveraging the fact that every
\LTLf formula can be represented by a DFA that accepts precisely the
finite traces satisfying the formula
\cite{Giacomo2013}, we begin by defining the DFA of $\varphi$ below. 
\begin{definition}[DFA]
    Let $\varphi$ be an \LTLf formula defined over the set of atomic propositions $\AP$. The deterministic finite automaton (DFA) associated to $\varphi$ is a tuple $\Acal^\varphi = (Z, z_\mathrm{init}, 2^\AP, \delta, Z_\text{acc})$, where $Z$ is the finite set of states, $z_\mathrm{init}\in Z$ is the initial state, $2^\AP$ is the alphabet or set of symbols, $\delta:Z\times 2^\AP \rightarrow Z$ is the deterministic transition function, and $Z_\text{acc} \subseteq Z$ is the set of accepting states.
\end{definition}
Given a trace $l = l_0 \dots l_T \in (2^{AP})^{T-1}$, a run $z = z_0\dots z_{T}$ is induced on $\A^\varphi$, where $z_0 = z_\mathrm{init}$ and $z_{t+1} = \delta(z_t,l_t)$ for all $t\in \{0,\dots,T-1\}$. 
Trace $l$ is called \textit{accepting} if the induced run ends in an accepting state, i.e., $z_{T} \in Z_\text{acc}$.
Trace $l \models \varphi$ if and only if it is accepting on $\A^\varphi$~\cite{de2013linear}.

Next, we define the product $\Ucal^\varphi$ between the UMDP $\Ucal$ and $\Acal^\varphi$, which is a different UMDP of the same class as $\Ucal$. The product evolves according to the joint transitions of $\Ucal$ and $\Acal^\varphi$, thus representing the evolution of $\Ucal$ as well as its progress in satisfying $\varphi$.

%
\begin{definition}[Product UMDP]
\label{def:product}
    Given a UMDP $\Ucal$ and the DFA $\Acal^\varphi$, we define the \emph{product UMDP} $\Ucal^\varphi := \Ucal \times \Acal^\varphi$ 
    as the UMDP $\Ucal^\varphi := (S^\varphi, A, \Pcal^\varphi, \AP,L^\varphi)$, where $S^\varphi := S\times Z$, $L^\varphi(s,z) = L(s)$ for all $s\in S$ and $z\in Z$, and $\Pcal^\varphi := \{\Pcal_{(s,z),a}^\varphi : (s,z)\in S^\varphi, a\in A\} \subset \Delta(S^\varphi)$, with%
    \begin{multline}
        \Pcal_{(s,z),a}^\varphi := \bigg\{P^\varphi \in \Delta(S^\varphi) :\\
        P^\varphi(s',\delta(z,L(s'))) = P(s')\:,\:P\in \Pcal_{s,a}, s' \in S \bigg\},
    \end{multline}
    for all $s\in S$, $z\in Z$ and $a\in A$.
\end{definition}
The product UMDP $\Ucal^\varphi$ enables obtaining a strategy that robustly maximizes the probability that the paths of $\Ucal^\varphi$ satisfy $\varphi$, as well as sound bounds on the aforementioned probability. Moreover, these results are obtained by solving a simple robust reachability problem on the product. One of the main algorithms to solve such a problem in an UMDP is robust value
iteration (RVI). This is an iterative $2\tfrac{1}{2}$-player game in which the first player deterministically picks the actions in order to maximize the reachability probability, whereas the second player picks the transition probability distributions. The subsequent evolution is therefore random: the successor state is selected by the remaining 1/2 player, denoted \emph{nature}. If the adversary aims to minimize (maximize) the reachability probability, the resulting value function is pessimistic (optimistic), or robust. Together,
these value functions provide a range of
reachability, i.e., satisfaction, probabilities which is consistent with the
UMDP.
\begin{definition}[Robust Value Iteration]
\label{def:RVI}
    Consider the UMDP $\Ucal := (S, A, \Pcal, \AP, L)$ as well as its product $\Ucal^{\varphi}$ with the DFA $\Acal^\varphi$. We denote by $(\underline v_k)_{k \le T}$ and $(\overline v_k)_{k \le T}$, the sequences of \emph{pessimistic} and \emph{optimistic} value functions $\underline v_k,\overline v_k : S^\varphi \to [0,1]$ satisfying $\underline v_0 =\overline v_0 = \mathds{1}_{Z_\text{acc}}$ and
    \begin{align}
        &\underline v_{k+1}(s,z) \label{eq:rvi_lower}\\
        &:= \mathds{1}_{Z_\text{acc}}(z) + \mathds{1}_{Z\setminus Z_\text{acc}}(z) \max_{a\in A}\min_{P \in\Pcal_{s,a}} \sum_{s'\in S} \underline v_k(s', \delta(z, L(s'))) P(s'),\nonumber\\
        &\overline v_{k+1}(s,z)\label{eq:rvi_upper}\\
        &:= \mathds{1}_{Z_\text{acc}}(z) + \mathds{1}_{Z\setminus Z_\text{acc}}(z) \max_{a\in A}\max_{P \in\Pcal_{s,a}} \sum_{s'\in S} \overline v_k(s', \delta(z, L(s'))) P(s')\nonumber,
    \end{align}
    for all $s\in S$ and $z\in Z$. We also denote the optimal robust strategy by $\sigma$, which is defined as
    \begin{align*}
        \sigma_t(s,z) :=\arg \max_{a\in A}\min_{P \in\Pcal_{s,a}} \sum_{s'\in S} \underline v_{T-t-1}(s', \delta(z, L(s'))) P(s')
    \end{align*}
    for all $t\in\{0,\dots,T-1\}$, $s\in S$ and $z\in Z$.
\end{definition}
The next step is to correctly refine the optimal robust strategy into a controller of System~\eqref{eq:sys}. We formally describe this process below.
\begin{proposition}
\label{prop:RVI}
    Let $\U := (S, A, \Pcal, \AP, L)$ be a sound abstraction of system System~\eqref{eq:sys}, and $(\underline v_k)_{k\le T}, (\overline v_k)_{k\le T}$ and $\sigma$ be as per Definition~\ref{def:RVI}. For each $k\le T$, Define $\underline p_k, \overline p_k : S^\varphi\to [0,1]$ by $\underline p_k(x) := \underline v_k(s,z)$ and $\overline p_k(x) := \overline v_k(s,z)$ for all $x\in X$ with $\rho(x) = s$ and $z = \delta(z_\text{init}, L(s))$. Let $\pi$ be a controller of System~\eqref{eq:sys} satisfying  $\pi(\omega_t^X) := \sigma(\omega_t^{\varphi}(t))$, where $\omega_t^{\varphi} \in \Omega_t^{\varphi}$ is the path of $\Ucal^{\varphi}$ generated by path $\omega_t^X \in \Omega_t^X$ of System~\eqref{eq:sys}. Then \cite{skovbekk2021formal}, for all $x_0 \in X$ and $k\le T$,
    \begin{itemize}
        \item $\mathrm{Pr}_{x_0}^{\pi}[\varphi, k], \mathrm{Pr}_{x_0}^{*}[\varphi, k] \in [\underline p_k(x_0), \overline p_k(x_0)]$.
    \end{itemize}
\end{proposition}
Proposition~\ref{prop:RVI} establishes that the pessimistic value function provides a guaranteed
lower bound on both the satisfaction probability under $\pi$ and the optimal satisfaction probability, whereas the optimistic value function
provides an upper bound. In the next section, we describe an approach for driving to zero the difference between the aforementioned bounds.

\section{Proof of Theorem~\ref{thm:asymptotic_optimality_noconfidence}}
    \label{sec:appendix}
Here we adapt the proof of \cite{gracia2026optimality}[Theorem 1] to our setting. The main differences are that: (i) we only need to prove that the ambiguity of the abstraction process vanishes along the given sequence of partition sizes; and (ii) \cite{gracia2026optimality} assumes that the distribution of the successor state has bounded support. All definitions and lemmas in this appendix support the proof of Theorem~\ref{thm:asymptotic_optimality_noconfidence}.

We start by providing some definitions used throughout the proof. For the sake of conciseness and in order to establish a symmetry between System~\eqref{eq:sys} and its abstractions, we denote as \emph{the system} the tuple $\mathcal{S} := (X,U,W,f,P_W,R,\AP,L)$. Given a measurable space $(X, \Fcal(X))$, we denote by $\mathcal{L}$ the \emph{Lebesgue measure}. Given a subset $A$ of $(X, \mathrm{dist})$, the measurable space $(A,\Fcal(A))$ and the probability measure $P \in \Delta(A)$, we also interpret, with a slight abuse of notation, this measure as an element of $\Delta(X)$, without formally defining its extension on $(X, \Fcal(X))$. Consequently, we sometimes write $\int_X f dP := \int_A f|_A \, dP$ for $f : X\rightarrow \reals$, with $f|_A$ being the restriction of $f$ to $A$.

Next, we define the quantization of the kernel of System~\eqref{eq:sys} on a given partition.
\begin{definition}
\label{def:quantized_kernel}
    Let $B^\eta$ be a partition of $X$ with parameter $\eta>0$ and set of representative points $S^\eta$. We define the quantization of the transition kernel $\Tau$ as the function $\Tau^\eta:\mathcal F(X)\times X\times U\to [0,1]$, such that $\Tau^\eta(\{s'\} \mid x,u) := \Tau(\rho^{-\eta}(s') \mid x,u)$ for all $x\in X$, $u\in U$ and $s'\in S$.
\end{definition}
Next, in analogy to the product UMDP being defined as the product between a UMDP and a DFA, (see Definition~\ref{def:product}), we define the \emph{product MDP} as th product between System $\Scal$ and th DFA. 
\begin{definition}[Product MDP]
\label{def:prod_mdp}
Let $\Acal^\varphi = (Z, z_\mathrm{init}, 2^\AP, \delta, Z_\text{acc})$ be the DFA corresponding to $\varphi$. The product $\Scal ^\varphi := \Scal \otimes \Acal^\varphi$ is an MDP $\Scal^\varphi := (X^\varphi, A, \Tau^\varphi, \AP, L^\varphi)$ over the hybrid space $X^\varphi = X\times Z$, with actions $A := U$, labeling function $L^\varphi(x,z) := L(x)$ for all $(x,z) \in X^\varphi$ and transition kernel $\Tau^\varphi$ defined as
\begin{align*}
    \Tau^\varphi(D \times \{z'\} \mid (x, z)) = 
        \Tau(\{x'\in D : z' = \delta(z, L(x'))\} \mid (x, z)),
\end{align*}
for all $x \in X$, $D \in \Fcal(X)$, $z, z' \in Z$.
\end{definition}
We next define the Bellman operators of the product MDP.
\begin{definition}[Bellman Operator]
    Consider the product MDP $\Scal^\varphi$ of $\Scal$ with the DFA $\Acal^\varphi$ as per Definition~\ref{def:prod_mdp}. Denote by $\Vcal^\varphi$ the set of value functions on $X^\varphi$, i.e., $\Vcal^\varphi := \{u : X^\varphi \rightarrow [0,1]\}$. Given a value function $u$, the Bellman operator $\mathbb{B}:\Vcal^\varphi \rightarrow \Vcal^\varphi$ of $\Scal^\varphi$ is defined as $\mathbb{B}[u](x,z) = \max_{a\in A} \mathbb{B}_a[u](x,z)$, with
\begin{align*}
    &\mathbb{B}_a[u](x,z) := \mathds{1}_{Z_\text{acc}}(z) + \mathds{1}_{Z\setminus Z_\text{acc}}(z)\int_{X^\varphi} u d\Tau^\varphi(\cdot \mid (x, z), a)\\
    &= \mathds{1}_{Z_\text{acc}}(z) + \mathds{1}_{Z\setminus Z_\text{acc}}(z)\int_X u(x', \delta(z, L(x'))) \Tau(dx' \mid x, a),
\end{align*}
for all $x\in X$ and $z\in Z$.
\end{definition}

In analogy with the previous definition, we now define the Bellman operators of a product UMDP.
\begin{definition}[Ambiguous Bellman Operators]
\label{def:ambiguous_bellman}
    Consider a UMDP abstraction $\Ucal^{\eta}$ of $\Scal$, with partition parameter $\eta$, and its product $\Ucal^{\eta,\varphi}$ with $\Acal^\varphi$. For each $u \in \Vcal^\varphi$, denote by $u^\eta \in \Vcal^\varphi$ the tightest piecewise constant minorizer of $u$ on the partition $B^\eta$, i.e., the value function satisfying $u^\eta(x,z) := \inf\{u(y,z) : y \in X, \rho^\eta(x) = \rho^\eta(y)\}$ for $x\in \Xabs$ and $z\in Z$, and $u^\eta(x,z) = 0$ elsewhere. We denote by $\underline{\mathbb{B}}^{\eta}, \overline{\mathbb{B}}^{\eta}:\Vcal^\varphi\rightarrow\Vcal^\varphi$ (respectively) the \emph{pessimistic} and \emph{optimistic} Bellman operators, defined as $\underline{\mathbb{B}}^{\eta}[\cdot](x,z) := \max_{a\in A} \underline{\mathbb{B}}_a^{\eta}[\cdot](x,z)$ and $\overline{\mathbb{B}}^{\eta}[\cdot](x,z) := \max_{a\in A} \overline{\mathbb{B}}_a^{\eta}[\cdot](x,z)$ for all $x\in \Xsafe$ and $z\in Z$, with
    \begin{align*}
        &\underline{\mathbb{B}}_a^{\eta}[u](x,z) := \mathds{1}_{Z_\text{acc}}(z) + \mathds{1}_{Z\setminus Z_\text{acc}}(z) \min_{P\in\Pcal_{s,a}^{\eta}} \int_{X} u^\eta(\cdot,\delta(z,L(\cdot))) dP,\\
        &\underline{\mathbb{B}}_a^{\eta}[u](x,z) := \mathds{1}_{Z_\text{acc}}(z) + \mathds{1}_{Z\setminus Z_\text{acc}}(z) \max_{P\in\Pcal_{s,a}^{\eta}} \int_{X} u^\eta(\cdot,\delta(z,L(\cdot))) dP,
    \end{align*}
    with $s = \rho(x)$ and
    for each $x \in \Xsafe$, $z\in Z$ and $a\in A$. We also define $\underline{\mathbb{B}}^\eta[u](x,z) = \overline{\mathbb{B}}^\eta[u](x,z) := 0$ for all $x\notin \Xsafe$ and $z\in Z$.
    %

    %
\end{definition}

In order to compare value functions of the abstraction and the original system, we need to express them in the same space. For this reason, we leverage the fact that the states of $\Ucal$ are also points in the state-space of $\Scal$.
The following proposition shows that one can obtain the results of Definition~\ref{def:RVI} using value functions in $\Vcal^\varphi$ and the ambiguous Bellman operators in Definition~\ref{def:ambiguous_bellman}. To avoid confusion, in this appendix we use the letter ``$v$'' to denote value functions defined on $S^\varphi$ while we employ the letter ``$u$'' for those on $X^\varphi$.
\begin{proposition}
\label{prop:rvi_appendix}
    Consider system $\mathcal{S}$ and a sound UMDP abstraction $\Ucal^\eta := (S^\eta, A, \Pcal^\eta, \AP, L)$ of $\Scal$, as well as the products $\Scal^\varphi$ and $\Ucal^{\eta,\varphi}$ with the DFA $\Acal^\varphi$. Define $(\underline u_k)_{k \le T},(\overline u_k)_{k \le T} \subset \Vcal^\varphi$ satisfying $\underline u_0, \overline u_0 = \mathds{1}_{Z_\text{acc}}$, $\underline u_{k+1} = \underline{\mathbb{B}}^{\eta}[\underline u_k]$ and $\overline u_{k+1} = \overline{\mathbb{B}}^{\eta}[\overline u_k]$ for all $k \le T$. Let $(\underline v_k)_{k \le T}$ and $(\overline v_k)_{k \le T}$ be as per Definition~\ref{def:RVI} and $\pi$ be as per Proposition~\ref{prop:RVI}. Additionally, define the sequence of value functions $(u_k)_{k \le T} \subset \Vcal^\varphi$ satisfying $u_0 = \mathds{1}_{Z_\text{acc}}$ and $u_{k+1} = \mathbb{B}[u_k]$ for all $k \le T$. Then, 
    \begin{itemize}
        \item Each $\underline u_k$ and $\overline u_k$ are piecewise constant value functions satisfying
    \begin{align*}
        &\underline u_k(x,z) = \underline v_k(s,z),\\
        &\overline u_k(x,z) = \overline v_k(s,z),
    \end{align*}
    for all $x\in X$, $z\in Z$ and $s\in S$ such that $s = \rho^\eta(x)$.
    \item $P_{x_0}^{\pi}[\varphi,k] = p_k(x_0) = u_k(x_0,z_0)$ for $z_0 = \delta(z_\mathrm{init}, L(x_0))$, $x_0\in X$ and $k\le T$ (\cite{bertsekas1996stochastic,wolff2012robust}),
    \item $P_{x_0}^{\pi}[\varphi,k] \in [\underline u_k(x_0,z_0),\overline u_k(x_0,z_0)]$ for $z_0 = \delta(z_\mathrm{init}, L(x_0))$, $x_0\in X$ and $k\le T$ \cite{jackson2021strategy}.
\end{itemize}
\end{proposition}
\begin{proof}
    The proof relies on the fact that the ambiguous Bellman operators $\underline{\mathbb{B}}$ and $\overline{\mathbb{B}}$ map piecewise constant functions to piecewise constant functions. 
    Then, an induction argument yields the desired result.
\end{proof}
Next, we state four lemmas required for the proof of Theorem~\ref{thm:asymptotic_optimality_noconfidence}. First, Lemma~\ref{lema:u_z_zero} asserts that the value functions of a product UMDP are uniformly zero for $z\in z_\unsafe$.
\begin{lemma}
    \label{lema:u_z_zero}
    Let $(\underline u_k)_{k\le T}, (\overline u_k)_{k\le T}$ and $(u_k)_{k\le T}$ be as per Proposition~\ref{prop:rvi_appendix}. Then, $\underline u_k(\cdot,z_\unsafe) = \overline u_k(\cdot,z_\unsafe) = u_k(\cdot,z_\unsafe) = 0$ for all $k\le T$.
\end{lemma}
\begin{proof}
    The proof is by induction and leverages the fact that $z_\text{unsafe}$ is absorbing, i.e., that $\delta(z, L(x')) = z_\unsafe$ for all $x'\in X$. Start by assuming that $\underline u_k(\cdot,z_\unsafe) = \overline u_k(\cdot,z_\unsafe) = u_k(\cdot,z_\unsafe) = 0$ for some $k\le T$. Then, by definition of the operators $\underline{\mathbb{B}}^\eta, \overline{\mathbb{B}}^\eta$ and $\mathbb{B}$, $\underline u_{k+1}(\cdot,z_\unsafe) = \overline u_{k+1}(\cdot,z_\unsafe) = u_{k+1}(\cdot,z_\unsafe) = 0$. As the assumption holds for $k=0$, an induction argument yields the desired result.
\end{proof}
Contrary to the setting of \cite{gracia:Onoptimality}, in this work we allow the distribution of the successor state to have bounded support. For this reason, Lemma~\ref{lema:u_z_zero} becomes crucial in our setting, as the entirety of $X$, which might be unbounded, is partitioned. 

The following lemma, is adapted from Lemma~$3$ in \cite{gracia:Onoptimality}.
\begin{lemma}
\label{lemma:aux_2_term}
    Consider system $\mathcal{S}$ and a sequence of partition sizes $\eta \equiv (\eta_i)_{i\in\naturals}$ with $\eta_i >0$ and $\eta_i \to 0$. Let $\mathrm{Abs}_\ismdp$ be the the ISMDP abstraction procedure that returns, for each $\eta_i$ the ISMDP abstraction $\Ucal^{\eta_i} = (S^\eta,A,\Pcal^{\eta_i},\AP,L) := \mathrm{Abs}_\ismdp(\eta_i)$ as per Definition~\ref{def:ismdp_abstraction}. Assume that each $\U^{\eta_i}$ is a sound abstraction of $\Scal$ and $\lim_{i\to\infty} \phi(\Ucal^{\eta_i}) = 0$, where $\phi(\Ucal^{\eta_i})$ is the ambiguity diameter of UMDP $\Ucal^{\eta_i}$ (see Theorem~\ref{thm:ambiguity_diam}). Let $u \in \Vcal^\varphi$, with $u(\cdot, z)$ being uniformly continuous on $X$ for all $z\in Z$, and define $u_{z} := u(\cdot, \delta(z,L(\cdot)))$ for all $z\in Z$. 
    Furthermore,
    for each $x\in \Xsafe$, $a\in A$ and $i\in\naturals$, let $P_{x,a}^{\eta_i}$ be an arbitrary distribution in $\Pcal_{s,a}^{\eta_i}$, with $s = \rho(x)$. Then it holds that, for each $z\in Z$ and $a\in A$,
    \begin{align*}
        \lim_{i\to\infty} \left| \int_X u_z dP_{x,a}^{\eta_i} - \int_X u_z d\Tau^{\eta_i}(\cdot \mid x, a) \right| = 0
    \end{align*}
    uniformly on $x\in \Xsafe$.
\end{lemma}

\begin{proof}[Proof of Lemma~\ref{lemma:aux_2_term}]
    Let $D_\epsilon := \cup_{r\in R}\partial r \oplus \Bcal(0, \epsilon)$. Fix $z\in Z$ and $a\in A$. Note that $u_z$ is uniformly continuous on each $r \in R$, because $u(\cdot, z')$ is uniformly continuous on $X$ for each $z'\in Z$ and $\delta(z, L(\cdot))$ is constant on each $r\in R$. This result, in conjunction with finiteness of $|R|$, makes $u_z$ uniformly continuous on $X\setminus D_\epsilon$, with some modulus of continuity $\mu_{u_z, \epsilon}$ that is concave and non-decreasing. By \cite{mcshane1934extension}, there exists a function $u_\epsilon' :X\rightarrow \reals$ that is uniformly continuous on $X$, agrees with $u_z$ on $X\setminus D_\epsilon$ and for which $\mu_{u_z,\epsilon}$ is also a valid modulus of continuity. We define $u_\epsilon:X\to[0,1]$ as $u_\epsilon(x) := \max\{0,\min\{u_\epsilon'(x), 1\}\}$ for all $x\in X$, and note that $\mu_{u_z, \epsilon}$ is also a modulus of continuity for $u_\epsilon$. Define also $\nu_\epsilon:X\to[0,1]$ as $\nu_\epsilon = u_z - u_\epsilon$, which is zero on $X \setminus D_\epsilon$. By \cite{gracia:Onoptimality}[Lemma~1] and since $|\nu_\epsilon| \le 1$, 
    \begin{align*}
        &| \int_X u_z dP_{x,a}^{\eta_i} - \int_X u_z d\Tau^{\eta_i}(\cdot \mid x, a) |\\
        &\le | \int_X u_\epsilon dP_{x,a}^{\eta_i} - \int_X u_\epsilon d\Tau^{\eta_i}(\cdot \mid x, a) | +\\
        &+ | \int_X \nu_\epsilon dP_{x,a}^{\eta_i} - \int_X \nu_\epsilon d\Tau^{\eta_i}(\cdot \mid x, a) |\\
        &\le \mu_{u_z,\epsilon}(\W(P_{x,a}^{\eta_i}, \Tau^{\eta_i}(\cdot \mid x, a))) + \\
        &+ P_{x,a}^{\eta_i}(D_\epsilon) + \Tau^{\eta_i}(D_\epsilon \mid x, a).
    \end{align*}
    By soundness of $\Ucal^{\eta_i}$, $\Tau^{\eta_i}(\cdot \mid x,a) \in \Pcal_{s,a}^{\eta_i}$, and $\W(P_{x,a}^{\eta_i}, \Tau^{\eta_i}(\cdot \mid x, a)) \le \mathrm{diam}_\W(\Pcal_{s,a}^{\eta_i}) \le \phi(\eta)$. Next, we bound $P_{x,a}^{\eta_i}(D_\epsilon)$. The previous result implies that there exists a coupling $\gamma \in \Delta(X\times X)$ with marginals $\Tau^{\eta_i}(\cdot \mid x, a)$ and $P_{x,a}^{\eta_i}$, implying that we can express $P_{x,a}^{\eta_i}(D_\epsilon) = \gamma(X \times D_\epsilon)$, and which has transport cost $\int_{X\times X} |x' - y'|d\gamma(x',y') \le \phi(\eta_i)$. Now, the event $X \times D_\epsilon$ satisfies
    \begin{align*}
        \Xabs\times D_\epsilon &= \{(x,y)\in X\times X : y \in D_\epsilon\}\\
        &\subseteq \{(x',y')\in X\times X : x' \in D_{2\epsilon}\} \cup\\
        &\cup \{(x',y')\in X\times X : |x'-y'| > \epsilon\}. 
    \end{align*}
    Therefore, 
    \begin{align*}
        P_{x,a}^{\eta_i}(D_\epsilon) \le \Tau^{\eta_i}(D_{2\epsilon} \mid x, a) + \gamma(\{(x',y') : |x'-y'| > \epsilon\}),
    \end{align*}
    where Chebyshev's inequality gives us $\gamma(\{(x',y') : |x'-y'| > \epsilon\}) \le (1/\epsilon)\int_{X\times X}|x' - y'|d\gamma(x',y') \le \phi(\eta_i)/\epsilon$. Next, we bound $\Tau^{\eta_i}(D_{2\epsilon} \mid x, a)$. Next, recall that, by definition of the partition $B^{\eta_i}$, $\mathrm{dist}(\partial\Xabs,\Xsafe) > 0$ and $\Xabs$ is simply connected. Then, for $\epsilon$ small enough and $i$ large enough, $D_{2\epsilon+\eta_i} \subseteq \Xabs$. This implies that $\mathrm{diam}(b) \le 2\eta_i$ for all regions $b\in B^{\eta_i}$ that have a nonempty intersection with $D_{2\epsilon}$, as all $b\subseteq \Xabs$ satisfy that condition. Then,
    \begin{align*}
        &\Tau^{\eta_i}(D_{2\epsilon}  \mid x, a)\\
        &=\sum_{b\in B^{\eta_i}} \Tau^{\eta_i}(b\cap D_{2\epsilon}  \mid x, a) = \sum_{b\in B^{\eta_i} : b\cap D_{2\epsilon} \neq \emptyset} \Tau^{\eta_i}(b \cap D_{2\epsilon} \mid x, a)\\ 
        &\le \sum_{b\in B^{\eta_i} : b\cap D_{2\epsilon} \neq \emptyset} \Tau^{\eta_i}(b \mid x, a) = \Tau(\bigcup_{b\in B^{\eta_i} : b\cap D_{2\epsilon} \neq \emptyset} b \mid x, a)\\
        &\le \Tau(D_{2\epsilon + 2\eta_i}  \mid x, a) \le \overline \tau \mathcal{L}(D_{2\epsilon + 2\eta_i}).
    \end{align*}
    Putting the previous bounds together we obtain that, for $\epsilon>0$ small enough and $i$ large enough,
    \begin{align*}
        &| \int_X u_z dP_{x,a}^{\eta_i} - \int_X u_z d\Tau^{\eta_i}(\cdot \mid x, a) |\\
        &\le \mu_{u_z,\epsilon}(\phi(\eta_i)) + 
        \phi(\eta_i)/\epsilon + \overline \tau (\mathcal{L}(D_{2\epsilon + 2\eta_i}) + \mathcal{L}(D_{\epsilon + 2\eta_i}) ).
    \end{align*}
    Let $\theta > 0$ and choose $\epsilon > 0$ and $i_0\in\naturals$ such that $\overline \tau (\mathcal{L}(D_{2\epsilon + 2\eta_i}) + \mathcal{L}(D_{\epsilon + 2\eta_i}) ) \le \theta/2$ for all $i \ge i_0$. Given that $\epsilon$, pick $i_0' \ge i_0$ such that $\mu_{u_z,\epsilon}(\phi(\eta_i)) + \phi(\eta_i)/\epsilon \le \theta/2$ for all $i \ge i_0'$, which is always possible since $\mu_{u_z,\epsilon}$ is a valid modulus of continuity. Note that picking $i_0' \ge i_0 $ only makes the terms $\overline \tau (\mathcal{L}(D_{2\epsilon + 2\eta_i}) + \mathcal{L}(D_{\epsilon + 2\eta_i}) )$ smaller. Hence, it is evident that, for all $i\ge i_0'$, it holds that $| \int_X u_z dP_{x,a}^{\eta_i} - \int_X u_z d\Tau^{\eta_i}(\cdot \mid x, a) | \le \theta$. Since such a $i_0'$ exists for each $\theta > 0$ independently from $x\in \Xsafe$, it follows that $\lim_{i\to\infty}| \int_X u_z dP_{x,a}^{\eta_i} - \int_X u_z d\Tau^{\eta_i}(\cdot \mid x, a) |=0$  uniformly in $x \in \Xsafe$. The proof is concluded by observing that $z\in Z$ and $a\in A$ were arbitrary choices.
\end{proof}
The following lemma is adapted from Lemma~$4$ in \cite{gracia:Onoptimality}.
\begin{lemma}
\label{lemma:aux_3_term}
    Let $\Ucal^\eta := (S^\eta,A,\Pcal^\eta,\mathrm{AP}, L
    )$ be a sound UMDP abstraction of $\Scal$ with partition size $\eta>0$. Let $u_z$ be as defined in Lemma~\ref{lemma:aux_2_term} for each $z\in Z$ and $u_z(x') = 0$ for all $x' \notin \Xabs$. Then, it holds that, for each $z\in Z$ and $a\in A$,
    \begin{align*}
        \lim_{\eta\to 0} \left| \int_X u_z d\Tau^{\eta}(\cdot \mid x, a) - \int_X u_z d\Tau(\cdot \mid x, a) \right| = 0
    \end{align*}
    uniformly on $x\in \Xsafe$.
\end{lemma}

\begin{proof}[Proof of Lemma~\ref{lemma:aux_3_term}]
For each $r\in R$, let $\mu_{u,z,r}$ denote a modulus of continuity of $u_z$ over $r$, meaning that
\begin{align*}
    | u_z(x') - u_z(y') | \le \mu_{u,z,r}( \|x' - y'\| ),
\end{align*}
for all $x', y' \in r$. Let also $\mu_{u,z}(\psi) := \max_{r\in R} \mu_{u,z,r}(\psi)$ for all $\psi \ge 0$. Denote by $r(s') \in R$ the region of interest that contains $s'\in S^{\eta}$. Furthermore, note that, by  Lemma~\ref{lema:u_z_zero}, $u_z$ is zero outside of $\Xabs$. Then,
\begin{multline*}
    |\int_X u_z d\Tau^{\eta}(\cdot \mid x, a) - \int_X u_z d\Tau(\cdot \mid x, a) |\\
    \le \sum_{ \substack{b\in B^{\eta}\\ b\subseteq\Xabs}} \bigg|  \Tau^{\eta}(b \mid x, a) \sup_{x'\in b} u_z(x') - \Tau(b \mid x, a) \inf_{y'\in b} u_z(y') \bigg|\\
    = \sum_{ \substack{b\in B^{\eta}\\ b\subseteq\Xabs}} \Tau(b \mid x, a) \sup_{x', y'\in b} | u_z(x')  -  u_z(y') |\\
    \le \sum_{s'\in S^{\eta}\cap \Xabs} \Tau(\rho^{-\eta}(s') \mid x, a) \mu_{u,z,r(s')}(2\eta)
    \le \max_{z\in Z,r\in R} \mu_{u,z,r}(2\eta),
\end{multline*}
uniformly on $x\in \Xsafe$. Noting that $\lim_{\eta \to 0} \mu_{u,z, r}(2\eta) = 0$ and that $Z$ and $R$ are finite sets, then $\lim_{\eta \to 0} \max_{z\in Z,r\in R} \mu_{u,z,r}(2\eta) = 0$, which concludes the proof.
\end{proof}

The following lemma, which is adapted from Lemma~$5$ in \cite{gracia:Onoptimality}, bounds the difference between the outputs of the Bellman operators of $\Scal^\varphi$ and $\Ucal^\varphi$, where the later is a product ISMDP.
\begin{lemma}
\label{lemma:uc_operator}
    Consider system $\mathcal{S}$ and a sequence of partition sizes $\eta \equiv (\eta_i)_{i\in\naturals}$ with $\eta_i >0$ and $\eta_i \to 0$. Let $\mathrm{Abs}_\ismdp$ be the abstraction procedure that returns, for each $\eta_i$, the ISMDP $\Ucal^{\eta_i} = (S^{\eta_i},A,\Pcal^{\eta_i},\mathrm{AP}, L
    ) = \mathrm{Abs}_\mathbb{U}(\eta_i)$ as per Definition~\ref{def:ismdp_abstraction}. Assume that each $\Ucal^{\eta_i}$ is a sound abstraction of $\Scal$ and $\lim_{i\to\infty} \phi(\Ucal^{\eta_i}) = 0$, where $\phi(\Ucal^{\eta_i})$ is the ambiguity diameter of the ISMDP $\Ucal^{\eta_i}$ (see Theorem~\ref{thm:ambiguity_diam}). Let  $u\in\Vcal^\varphi$ with $u(\cdot, z_\text{unsafe}) = 0$, and $u(\cdot,z)$ be uniformly continuous on $X$ for all $z\in Z$.  
    Then, for each $z\in Z$,
    \begin{align*}
        \lim_{i\to\infty} |\underline{\mathbb{B}}^{\eta_i}[u](x,z) - \mathbb{B}[u](x,z)| = 0
    \end{align*}
    uniformly on $x\in \Xsafe$.
\end{lemma}

\begin{proof}[Proof of Lemma~\ref{lemma:uc_operator}]
Let $x \in \Xsafe$, $s = \rho(x)$ and $z \in Z$. Note that
\begin{multline*}
    |\underline{\mathbb{B}}^{\eta_i}[u](x,z) - \mathbb{B}[u](x,z)|\\
    = |\max_{a\in A} \underline{\mathbb{B}}_a^{\eta_i}[u](x,z) - \max_{a\in A} \mathbb{B}_a[u](x,z)|\\
    \le \max_{a\in A} |\underline{\mathbb{B}}_a^{\eta_i}[u](x,z) - \mathbb{B}_a[u](x,z)|,
\end{multline*}
where the inequality follows from \cite{gracia2026optimality}[Equation 6]. Therefore, it suffices to prove uniform convergence of $|\underline{\mathbb{B}}_a^{\eta_i}[u](x,z) - \mathbb{B}_a[u](x,z)|$ for all $a\in A$. Pick $a \in A$ and denote $$P^{\eta_i*}_{x,a} \in \arg\min_{P\in\Pcal_{s,a}^{\eta_i}}\int_X u^{\eta_i}(\cdot,\delta(z,L(\cdot))) dP.$$ Let $u_z := u(\cdot,\delta(z,L(\cdot)))$ and $u_z^{\eta_i} := u^{\eta_i}(\cdot,\delta(z,L(\cdot)))$. Then,
\begin{multline}
\label{eq:uc_terms}
    |\underline{\mathbb{B}}_a^{\eta_i}[u](x,z) - \mathbb{B}_a[u](x,z)| \\
    \le | \int_X u_z^{\eta_i} dP_{x,a}^{\eta_i*} - \int_X u_z d\Tau(\cdot \mid x, a) |\\
    \le | \int_X u_z^{\eta_i} dP_{x,a}^{\eta_i*} - \int_X u_z dP_{x,a}^{\eta_i*} |\\
    + | \int_X u_z dP_{x,a}^{\eta_i*} - \int_X u_z d\Tau^{\eta_i}(\cdot \mid x, a) |\\
    + | \int_X u_z d\Tau^{\eta_i}(\cdot \mid x, a) - \int_X u_z d\Tau(\cdot \mid x, a) |.
\end{multline}
Since $u_z$ is zero outside of $\Xabs$, we obtain the following bound on the first term in Equation~\eqref{eq:uc_terms}: 
\begin{align*}
    &| \int_X u_z^{\eta_i} dP_{x,a}^{\eta_i*} - \int_X u_z dP_{x,a}^{\eta_i*} |\\
    \le& \sum_{ \substack{b\in B^{\eta_i}\\ b\subseteq\Xabs}} \int_b |u_z^{\eta_i}(x') - u_z(x')| dP_{x,a}^{\eta_i*}(x')\\
    \le& \sum_{ \substack{b\in B^{\eta_i}\\ b\subseteq\Xabs}} | \sup_{x'\in b} u_z(x') - \inf_{x'\in b} u_z(x') | P_{x,a}^{\eta_i*}(b)\\
    \le& \sum_{ \substack{b\in B^{\eta_i}\\ b\subseteq\Xabs}} \sup_{x', y'\in b} |  u_z(x') - u_z(x') | P_{x,a}^{\eta_i*}(b)\\
    \le& \sum_{s'\in S^{\eta_i}\cap \Xabs} \mu_{u,z,r(s')}(2\eta_i) P_{x,a}^{\eta_i*}(\rho^{-\eta_i}(s'))\\
    \le& \max_{z\in Z,r\in R}\mu_{u,z,r}(2\eta_i).
\end{align*}
Since the previous bound holds for all $x\in \Xsafe$, the first term in \eqref{eq:uc_terms} converges to $0$ uniformly on $x\in \Xsafe$.

Next, we bound the second term in \eqref{eq:uc_terms}. Since $\Ucal^{\eta_i}$, $\phi(\eta_i)$, $u_z$ and $P_{x,a}^{\eta_i*}$ satisfy the conditions of Lemma~\ref{lemma:aux_2_term}, the second term in \eqref{eq:uc_terms} converges to $0$ uniformly on $x\in \Xsafe$.

Finally we bound the third term in \eqref{eq:uc_terms}. Since $u_z$ satisfies the conditions of Lemma~\ref{lemma:aux_3_term}, the third term in \eqref{eq:uc_terms} converges to $0$ uniformly over $x\in \Xsafe$.

By the previous reasoning, $|\underline{\mathbb{B}}_a^{\eta_i}[u](x,z) - \mathbb{B}_a[u](x,z)|$ converges to $0$, as $i\to\infty$, uniformly on $x \in \Xsafe$ for all actions $a\in A$. By finiteness of $A$, it follows that $|\underline{\mathbb{B}}^{\eta_i}[u](x,z) - \mathbb{B}[u](x,z)|$ also converges to $0$ uniformly on $x \in \Xsafe$, concluding the proof.
\end{proof}
%
%
We finally have all the ingredients to prove Theorem~\ref{thm:asymptotic_optimality_noconfidence}.
\begin{proof}[Proof of Theorem~\ref{thm:asymptotic_optimality_noconfidence}]
The proof is very similar to that of \cite{gracia2026optimality}[Theorem 1]. The main difference is that we only need to prove that the ambiguity of the abstraction process vanishes along the given sequence of partition sizes. This proof makes use of Lemmas~\ref{lemma:aux_2_term} and \ref{lemma:aux_3_term} instead of Lemmas 3 and 4 in \cite{gracia2026optimality}.

Consider the sequences of value function $(u_k^i)_{k \le T}, (\underline u_k^i)_{k \le T} \subset\Vcal^\varphi$ defined in Proposition~\ref{prop:rvi_appendix}. Note that, by Lemma~\ref{lema:u_z_zero}, $u_k(\cdot, z_\text{unsafe}) = \underline u_k^{\eta_i}(\cdot, z_\text{unsafe}) = 0$ for all $k\le T$. By \cite{gracia:Onoptimality}[Lemma 6],
\begin{multline}
    \label{eq:DP_aux}
    \sup_{x\in \Xsafe, z\in Z} |u_T(x,z) - \underline u_T^i(x,z)| \\
    = \sup_{x\in \Xsafe, z\in Z} |\mathbb{B}[u_{T-1}](x,z) - \underline{\mathbb{B}}^{\eta_i}[\underline u_{T-1}^i](x,z)| \\
    \le \sup_{x\in \Xsafe, z\in Z}|\mathbb{B}[u_{T-1}](x,z) - \underline{\mathbb{B}}^{\eta_i}[u_{T-1}](x,z)| + \\
    + \sup_{x\in \Xsafe, z\in Z}|\underline{\mathbb{B}}^{\eta_i}[u_{T-1}](x,z) - \underline{\mathbb{B}}^{\eta_i}[\underline u_{T-1}^i](x,z)|\\
    \le \sup_{x\in \Xsafe, z\in Z}|\mathbb{B}[u_{T-1}](x,z) - \underline{\mathbb{B}}^{\eta_i}[ u_{T-1}](x,z)| + \\
    + \sup_{x\in \Xsafe, z\in Z}|u_{T-1}(x,z) - \underline u_{T-1}^i(x,z)|\\
    \le \sum_{k = 0}^{T-1} \sup_{x\in \Xsafe, z\in Z}|\mathbb{B}[u_k](x,z) - \underline{\mathbb{B}}^{\eta_i}[u_k](x,z)|.
\end{multline}
Pick $\epsilon > 0$, let $k \in \{0, 1, \dots, T-1\}$ and note that, by Lemma~\ref{lemma:uc_operator}, for all $\epsilon>0$ I can pick $i_k^0 > 0$ big enough so that for all $i \ge i_k^0$ it holds that $\sup_{x\in \Xsafe, z\in Z}|\mathbb{B}[u_k](x,z) - \underline{\mathbb{B}}^{\eta_i}[u_k](x,z)| < \epsilon/(T-1)$. Then, by Equation~\eqref{eq:DP_aux}, letting $i_0 := \max\{i_0^k : k \in \{0, 1, \dots, T-1\}\}$ guarantees that $\sup_{x\in \Xsafe, z\in Z}|u_T(x,z) - \underline u_T^i(x,z)| < \epsilon$ for all $i \ge i_0$. Therefore, $\lim_{i\to \infty} |u_T(x,z) - \underline u_T^i(x,z)| = 0$ uniformly in $x\in \Xsafe$ and $z\in Z$. This implies that $\underline p_T^i(x) = \underline u_T^i(x, \delta(z_\mathrm{init}, L(x)))$ converges to $p_T(x) = u_T(x, \delta(z_\mathrm{init}, L(x)))$ uniformly on $x\in \Xsafe$. Furthermore, note that if $x\notin \Xsafe$ it holds that $\delta(z_\mathrm{init},L(x)) = z_\text{unsafe}$, which implies that $p_T(x) := u_T(x,\delta(z_\mathrm{init}, L(x))) = 0$ and $\underline p_T^i(x) := \underline  u_T^i(x,\delta(z_\mathrm{init}, L(x))) = 0$. This, together with the previous result yields $\lim_{i\to\infty} |p_T(x) - \underline p_T^i(x)| = 0$ uniformly on $X$. 

By a similar reasoning, we observe that the upper bound $\overline p_T^i$ defined in Proposition~\ref{prop:RVI} also converges uniformly to $p_T$.  This concludes the proof.

%
\end{proof}
\section{Improving the Performance of ISMDP Abstraction via Support Estimation}
\label{sec:support}

In this section, we describe how to construct a less conservative ISMDP abstraction of System~\eqref{eq:sys} through support estimation.

In the context of data-driven abstractions, learning bounds on the probabilities associated to a large number of events is often too conservative. For example, in the context of data-driven IMDP abstractions, estimating bounds on the probability of transitioning, from a given state-action pair, to each possible successor state $s'\in S$ (see Equation~\eqref{eq:Gamma_imdp}) can result in vacuous synthesis guarantees \cite{Gracia:L4DC:2025}. The aforementioned work mitigates this issue by learning the intervals for a smaller subset of the state-space. Specifically, the work first defines, for each state-action pair and in a heuristic way, a set that might contain the successor with high probability. Then, it leverages data to bound said probability, and incorporates this constraint in the transition set. The resulting abstraction is significantly tighter, as the new constraint introduces coupling between the probability of transitioning to each successor outside the learned set.

We now incorporate this reasoning in our ISMDP-based abstraction-refinement framework. 
We begin by modifying the ISMDP Definition~\ref{def:ismdp}.

\begin{definition}[ISMDP]
    \label{def:ismdp_support}
    Let $\epsilon>0$ and $\U^\smdp := (S,A,\Pcal^\smdp,\AP,L)$ be an SMDP as per Definition~\ref{def:smdp}, with set of clusters $Q$. 
    For each $s\in S$ and $a\in A$: let $P_{s,a}^Q\in\Pcal(Q)$ be the probability distribution over clusters for the state-action pair $(s,a)$; let $\widetilde Q_{s,a} \subseteq Q$; and define the ambiguity set
    \begin{align}
        \Pcal_{s,a}^Q := \bigg\{P^Q & \in \Delta( Q) : \nonumber \\
        & \forall q\in \widetilde Q_{s,a}, \; P^Q(q) \in [\underline P(s,a,q), \overline P(s,a,q)] \nonumber \\
        & \hspace{25mm} \land \sum_{q\in \widetilde Q_{s,a}} P^Q(q) \ge 1-\epsilon \bigg\}.\label{eq:GammaQ_support}
    \end{align}
    of probability distributions over $Q$, where $0 \le \underline P(s,a,q) \le \overline P(s,a,q)$ $\le 1$ for all $q\in \widetilde Q_{s,a}$. Denote $P^Q \equiv (P_{s,a}^Q)_{s\in S,a\in A}$, $\widetilde Q \equiv (\widetilde Q_{s,a})_{s\in S,a\in A}$. Given the SMDP $\Ucal^\smdp$ and the ambiguity sets $\Pcal_{s,a}^Q$, an ISMDP is another UMDP $\Ucal^\ismdp = (S,A,\Pcal^\ismdp,\AP,L)$ where, for each $s\in S$ and $a\in A$, the set of transitions $\Pcal_{s,a}^\ismdp$ is
    \begin{align}
    \label{eq:Gamma_ismdp_support}
        \Pcal_{s,a} := \bigcup_{P^Q\in \Pcal_{s,a}^Q} \Pcal_{s,a}^\smdp(P^Q).
    \end{align}
\end{definition}

Next, we introduce a lemma that shows how to estimate the support of an unknown probability distribution from its data samples.
\begin{lemma}[Support Estimation \cite{shalev2014understanding}]
\label{lemma:support_estimation}
    Let $P \in \Delta(X)$ be a probability distribution and $\boldsymbol{\hat x}^{(1)},\dots, \boldsymbol{\hat x}^{(N)}$ be $N$ i.i.d. samples from $P$. Denote by $h \subset X$ the the smallest (in volume) axis-aligned box containing all $N$ samples. Then, for all $\beta_\text{supp}, \epsilon \in (0,1)$ such that $N \ge 2n\log(2n/\beta_\text{supp})/\epsilon$, it holds, with confidence at least $1-\beta_\text{supp}$, that $P(h) \ge 1-\epsilon$.
\end{lemma}

Besides axis-aligned rectangles, one could use richer sets that yielded a smaller volume. However, for simplicity, we use axis-aligned boxes here.

Next, leveraging~\ref{lemma:support_estimation}, we modify Lemma~\ref{lemma:GammaQ_support} to account for the constraint associated with learning the support of the successor state.
\begin{lemma}
\label{lemma:GammaQ_support}
    Let $P \in \Delta(X)$ be a probability distribution, $\boldsymbol{\hat x}^{(1)},\dots, \boldsymbol{\hat x}^{(N)}$ be $N$ i.i.d. samples from $P$, $h$ be obtained from the $N$ samples as per Lemma~\ref{lemma:support_estimation}, and $\beta_\text{pair}, \epsilon \in (0,1)$. Define $S_h :=  \left\{s \in S : \rho^{-1}(s)\cap h \neq \emptyset\right\}$ and
    \begin{align*}
        \underline P(s) := \frac{|\{i \le N : \boldsymbol{\hat x}^{(i)} \in \rho^{-1}(s)\}|}{N} -\epsilon,\\
        \overline P(s) := \frac{|\{i \le N : \boldsymbol{\hat x}^{(i)} \in \rho^{-1}(s)\}|}{N} +\epsilon.
    \end{align*}
    Also, define the finitely-supported distribution $P \in \Delta(S)$ such that $P(s) := P(\rho^{-1}(s))$ for all $s\in S$, and the ambiguity set
    \begin{multline}
        \widetilde \Pcal := \bigg\{P'\in \Delta(S) :\\
        \forall s\in S_h, \; P'(s) \in [\underline P(s), \overline P(s)]
        \land \sum_{s\in S_h} P'(s) \ge 1-\epsilon \bigg\}.
    \end{multline}
    Then, if
    \begin{align*}
        N \ge \max \left\{\frac{2n}{\epsilon}\log\left(\frac{4n}{\beta_\text{pair}}\right), \frac{1}{2\epsilon^2} \log\left(\frac{4|S|}{\beta_\text{pair}}\right)\right\},
    \end{align*}
    it holds that $P\in\widetilde \Pcal$ with confidence at least $1-\beta_\text{pair}$.
\end{lemma}
\begin{proof}{Proof.}
    Let $\beta_\text{hoeff} := \beta_\text{pair}/(2|S|)$ and $\beta_\text{supp} := \beta_\text{pair}/2$. By Lemma~\ref{lemma:support_estimation}, if $N \ge 2n\log(2n/\beta^\text{hoeff})/(2\epsilon)$, then $P(h) \ge 1 - \epsilon$ with confidence at least $1-\beta_\text{hoeff}$. Furthermore, since $\bigcup_{s\in S_h}\rho^{-1}(s) \supseteq h$, then $\sum_{s\in S_h} P(s) = \sum_{s\in S_h} P(\rho^{-1}(s)) \ge P(h)$, and $\bigcup_{s\in S_h}\rho^{-1}(s) \ge 1-\epsilon$ also with confidence at least $1-\beta_\text{hoeff}$. Next, for each $s\in S$ and $N \ge \log(2/\beta^\text{hoeff})/(2\epsilon^2)$, Hoeffding's inequality guarantees that $P(s) \in [\underline P(s), \overline P(s)]$ with confidence no lower than $1 - \beta^\text{hoeff}$. Combining the confidences for all $s\in S$ with $1-\beta_\text{supp}$ through the union bound\footnote{Since $S_h$ is data-dependent, the union bound needs to be taken over all $s\in S$.}, we obtain that $P \in \widetilde \Pcal$ with overall confidence no lower than $1-\sum_{s\in S} \left( \beta_\text{hoeff} + \beta_\text{supp} \right) = 1-\beta_\text{pair}$, which concludes the proof.
\end{proof}

Lemma~\ref{lemma:GammaQ_support} describes how to obtain a high-confidence ambiguity set for an unknown probability distribution by leveraging i.i.d. samples from said distribution. In our ISMDP abstraction, we use Lemma~\ref{lemma:GammaQ_support} to define the ambiguity set $\Pcal^Q_{s,a}$ of distributions over clusters for each state-action pair $(s,a)$.

We now define the ISMDP abstraction in analogy to Definition~\ref{def:ismdp_abstraction}.
\begin{definition}[ISMDP Abstraction]
    \label{def:ismdp_abstraction_support}
    Let $\epsilon \in (0,1)$ and $B$ be a partition of $X$ as per Definition~\ref{def:partition_ismdp}, with partition size $\eta >0$ and set of representative points $S$. For each $s\in S$, define the cluster $q_{s} := \{s'\in S : \rho^{-1}(s') \cap \left( \rho^{-1}(s)\oplus \Bcal(0, L\eta) \right) \neq \emptyset \}$, and let $ Q := \{q_s: s\in S\}$. For each $s\in S$ and $a\in A$, let $D_{s,a} := \{\boldsymbol{\hat x}_+^{(i)}\}_{i=1}^N$ be a data set of $N$ i.i.d. observed successor states $\boldsymbol{\hat x}^{(i)}_+ = f(s,a,\boldsymbol{\hat w}^{(i)})$ of $(s,a)$ for some unobserved disturbance sample $\boldsymbol{\hat w}^{(i)} \sim P_W$. For each $s\in S_\safe$ and $a\in A$, let $h_{s,a}\subset X$ be the smallest (in volume) axis-aligned hyperrectangle such that $h_{s,a} \supseteq D_{s,a}$, and define $\widetilde Q_{s,a} := \left\{q_{s'} \in Q : \rho^{-1}(s')\cap h_{s,a} \neq \emptyset\right\}$. Define the ambiguity set $\Pcal_{s,a}^Q$ as the interval ambiguity set in Expression~\eqref{eq:GammaQ_support} with the following interval bounds for all $q_{s'}\in \widetilde Q_{s,a}$:
    \begin{align*}
        \underline P(s,a,q_{s'}) := \frac{|\{i \le N : \rho(\boldsymbol{\hat x}^{(i)}_+)=s'\}|}{N} -\epsilon\\
        \overline P(s,a,q_{s'}) := \frac{|\{i \le N : \rho(\boldsymbol{\hat x}^{(i)}_+)=s'\}|}{N} +\epsilon
    \end{align*}
    Let $\Ucal^\smdp(P^Q) := (S,A,\Pcal^\smdp(P^Q),\AP,L)$ be an SMDP as per Definition~\ref{def:smdp}, with set of clusters $Q$, $\widetilde Q \equiv (\widetilde Q_{s,a})_{s\in S,a\in A}$, $A := U$, and transition sets $\Pcal_{s,a}^\smdp(P_{s,a}^Q)$ parametric on some distribution $P_{s,a}^Q\in \Pcal_{s,a}^Q$ for all $s\in S_\safe$ and $a\in A$, and let $\Pcal_{s,a}^\smdp = \{\delta_{s}\}$ for all $s\notin S_\safe$ and $a\in A$. Given $\Ucal^\smdp(P^Q)$ and $\Pcal^Q$, we define the ISMDP abstraction of System~\eqref{eq:sys} as $\U^\ismdp = (S,A,\Pcal^\ismdp, \AP,L)$, where the transition set associated to $s\in S$ and $a\in A$ is as per Equation~\eqref{eq:Gamma_ismdp}.
\end{definition}

The following theorem establishes soundness of the ISMDP abstraction in analogy to Theorem~\ref{thm:soundness}.
\begin{theorem}[Soundness]
    \label{thm:soundness_support}
    Let $(D_{s,a})_{s\in S,a\in A}$ be datasets of size $N$ and $\U^\ismdp$ be an ISMDP of System~\eqref{eq:sys} obtained as per Definition~\ref{def:ismdp_abstraction_support} for some $\beta_\text{abs}\in(0,1)$ and $\epsilon \in (0,1)$ satisfying
    \begin{align*}
        N \ge \max \left\{\frac{2n}{\epsilon}\log\left(\frac{4n|S||A|}{\beta_\text{abs}}\right), \frac{1}{2\epsilon^2} \log\left(\frac{4|S|^2|A|}{\beta_\text{abs}}\right)\right\}.
    \end{align*}
    Then, $\U^\ismdp$ is a sound abstraction of System~\eqref{eq:sys} with confidence at least $1-\beta_\text{abs}$.
\end{theorem}
\begin{proof}
    Let $s\in S_\safe$, $a\in A$, and pick $x\in b = \rho^{-1}(s)$. Define $P_{x,a}\in \Delta(S)$ such that $P_{x,a}(s') = \kernel(\rho^{-1}(s') \mid x, a)$ for all $s'\in S$. By the law of total probability, we obtain that, for all $s'\in S$, $P_{x,a}(s') = \sum_{s_i\in S} P_W[f(x,a,w) \in \rho^{-1}(s') \land f(s,a,w) \in \rho^{-1}(s_i)]$. Denote $c_i := \{w\in W : f(s,a,w) \in \rho^{-1}(s_i)\}$ for all $s_i\in S$, and note that $C:=\{c_1,\dots,  c_{|S|}\}$ is a partition of $W$. Note that, by Lipschitz continuity of $f$, it holds that $f(x,a,w) \in B(f(s,a,w), L\eta)$ for every disturbance realization $w\in W$. Therefore, if $w$ is such that $f(s,a,w) \in \rho^{-1}(s_i)$, then $f(x,a,w) \in \rho^{-1}(s_i)\oplus \Bcal(0,L\eta)$ and, by definition of $q_{s_i}$, $s'\in q_{s_i}$. Hence, we can write $P_{x,a}(s') = \sum_{c_i\in C : s' \in q_{s_i}} P_W[f(x,a,w) \in \rho^{-1}(s') \land w \in c_i]$. For all $s' \in S$ and $i \in \{1,\dots,|C|\}$, let $\condprob_{x,a}(s' \mid q_i)$ denote the conditional probability of $f(x,a,w) \in \rho^{-1}(s')$ given that $w\in c_i$, i.e., $\condprob_{x,a}(s' \mid q_i) := P_W[ f(x,a,w) \in \rho^{-1}(s') \land w\in c_i]/P_W(c_i)$. Next, we check that $\condprob_{x,a}$ is supported on $q_i$, i.e., $\sum_{s'\in q_i} \condprob_{x,a}(s' \mid q_i) = 1$. Since $C$ is a partition of $W$, the events $\{w\in c_i : f(x,a,w) \in b_k\}$ and $\{w\in c_i : f(x,a,w) \in b_l\}$ are disjoint for all $b_k, b_l \in B$ with $b_k \neq b_l$. Hence, Boole's inequality is tight and yields
    \begin{align*}
        \sum_{s'\in q_i} \condprob_{x,a}(s' \mid q_i) = \sum_{s' \in q_i}\frac{P_W[f(x,a,w) \in \rho^{-1}(s') \land w\in c_i ]}{P_W(c_i)}\\
        = \frac{P_W [ f(x,a,w) \in \cup_{s'\in q_i} \rho^{-1}(s') \land  w\in c_i]}{P_W(c_i)}.
    \end{align*}
    Note that, by definition of $q_i$, if $w\in c_i$, then $f(s,a,w) \in \rho^{-1}(s_i)$ and $f(x,a,w) \in \cup_{s'\in q_i}$. Therefore, it holds that $\sum_{s'\in q_i} \condprob_{x,a}(s' \mid q_{s''}) = 1$, and thus $\condprob(\cdot \mid q_i)\in \Delta(q_i)$.
    Hence, $P_{x,a}(s') = \sum_{c_i\in C : s' \in q_i} \condprob(s' \mid q_i) P_W(c_i)$ for some $\condprob \in \Theta_{s,a}$, and this result holds for all $x\in b$. Next, denote $P_{s,a}^Q(q_i) := P_W(c_i)$ for all $q_i\in Q$, and note that, if $P_{s,a}^Q \in\Pcal_{s,a}^Q$, then $P_{x,a}\in \Pcal_{s,a}$ for all $x\in b$. Let $\beta_\text{pair} := \beta_\text{abs}/(|S||A|)$. By Lemma~\ref{lemma:GammaQ_support}, it holds that $P_{s,a}^Q\in \Pcal_{s,a}^Q$ with confidence at least $1-\beta_\text{pair}$. Therefore, it holds that $P_{x,a} \in \Pcal_{s,a}$ for all $x\in b$ with confidence at least $1-\beta_\text{pair}$. Taking the union bound over all states and actions yields that $P_{x,a}\in\Pcal_{s,a}$, with $s= \rho(x)$, for all $s\in S$ and $a\in A$ and with overall confidence $1-\sum_{s\in S, a\in A} \beta_\text{pair} = 1-\beta_\text{abs}$. This concludes the proof.
\end{proof}

Next, we analyze optimality of the ISMDP abstraction. We begin by stating the following theorem, which is analogous to Theorem~\ref{thm:ambiguity_diam}.
\begin{theorem}[Ambiguity Diameter]
\label{thm:ambiguity_diam_support}
    Let $\epsilon \in (0,1)$, $\eta>0$ and $\Ucal$ 
    be an ISMDP abstraction of System~\eqref{eq:sys} as per Definition~\ref{def:ismdp_abstraction_support} with partition size $\eta$. Let $\phi(\Ucal)$ 
    denote the ambiguity diameter of $\Ucal$, i.e., the maximum diameter of its ambiguity sets $\Pcal_{s,a}$ when quantified via the Wasserstein distance \cite{gracia:Onoptimality}. Then, for $\eta$ small enough, 
    $\phi(\Ucal) \le \mathrm{diam}(S) (|S|+1)\epsilon + (2L+4)\eta$.
\end{theorem}
\begin{proof}{Proof:}
Pick $s\in S$ $a\in A$ and $P_1, P_2 \in \Pcal_{s,a}$ which, by Definition~\ref{def:ismdp}, correspond to the distributions $P_1^Q,P_2^Q \in \Pcal_{s,a}^Q$ and to the sets of conditional distributions $\condprob_1 = (\condprob_1(\cdot \mid q))_{q\in Q}, \condprob_2 = (\condprob_2(\cdot \mid q))_{q\in Q}$. Define $P_3\in \Pcal_{s,a}$ as
\begin{align*}
    P_3(s') := \sum_{q\in \widetilde Q} \condprob_2(s'\mid q) P_1^Q(q)
\end{align*}
for all $s'\in S$. Next, write $\W(P_1,P_2) \le \W(P_1,P_3) + \W(P_3,P_2)$ and note that $P_1,P_3 \in \Pcal_{s,a}^\smdp(P^Q_1)$, where the latter denotes the transition set of the SMDP obtained by fixing $P^Q_1 \in \Pcal_{s,a}^Q$ in $\U^\ismdp$. Therefore, by \cite{gracia:Onoptimality}[Proof of Theorem 2] and by Lemma~\ref{lemma:partition_ismdp}, it follows that 
\begin{align*}
    &\W(P_1,P_3) \le \max_{s_1, s_2 \in q,\land  q\in Q} \|s_1 - s_2\|\\
    &\le \max_{s\in S} \mathrm{diam}(\rho^{-\eta}(s) \oplus \Bcal(0, L\eta)) + 2\eta
    \le 2(L + 2)\eta.
\end{align*}
Next, we bound $\W(P_3,P_2)$. By \cite{gibbs2002choosing}[Theorem 4],
\begin{align*}
    &\W(P_3,P_2) \le \mathrm{diam}(S) \mathrm{TV}(P_3,P_2)
    \le \frac{\mathrm{diam}(S)}{2}\sum_{s'\in S} |P_3(s')-P_2(s')|\\
    &\le \frac{\mathrm{diam}(S)}{2}\sum_{s'\in S} \left|\sum_{q\in Q}\condprob_2(s'\mid q) (P^Q_1(q)-P_2^Q(q))\right|\\
    &\le \frac{\mathrm{diam}(S)}{2} \sum_{q\in Q} | P^Q_1(q)-P^Q_2(q)|
    \le \frac{\mathrm{diam}(S)}{2} \!\! \sum_{q\in \widetilde Q_{s,a}} \!\! |P_1^Q(q) - P_2^Q(q)|\\
    &+ \frac{\mathrm{diam}(S)}{2} \!\!\!\!\!\! \sum_{q_{s'}\in Q \setminus \widetilde Q_{s,a}} \!\!\!\!\!\! P_1^Q(q) + P^Q_2(q)\le \mathrm{diam}(S)(|S| \epsilon + \epsilon).
\end{align*}
Putting the previous results together we obtain $$\W(P, P_2) \le \mathrm{diam}(S) (|S|+1)\epsilon + 2(L+2)\eta.$$ As this holds for all $P,P_2 \in \Pcal_{s,a}$, $s\in S$ and $a\in A$, we obtain $\phi(\eta) \le \mathrm{diam}(S) (|S|+1)\epsilon + 2(L+2)\eta$. This concludes the proof. 
\end{proof}

Finally, the following theorem assesses, in analogy with Theorem~\ref{thm:asymptotic_optimality}, the optimality of the abstraction-refinement process.
\begin{theorem}[Asymptotic Optimality]
\label{thm:asymptotic_optimality_support}
    Let $\varphi$ be an \LTLf formula, $T\in\naturals$ be a time horizon. Let $\eta \equiv (\eta_i)_{i\in \naturals}$ be a sequence of partition sizes such that $\eta_i > 0$, $\eta_i > \eta_{i+1}$ and $\lim_{i\to \infty} \eta_i = 0$. Let $\beta \in (0,1)$ and $\alpha:[0,\infty)\to[0,\infty)$ be a continuous function with $\alpha(y) = 0 \iff y=0$. For each $i\in \naturals$, let $\beta_i := 6\beta/(\pi i)^2$ and
    \begin{align}
        \label{eq:eps_i_support} \epsilon_i &:= \min\left\{1, \frac{\alpha(\eta_i)}{|S^{\eta_i}|}\right\}\\
        \label{eq:N_i_supp} N_i &:= \Bigg\lceil\max \left\{\frac{2n}{\epsilon_i}\log\left(\frac{4n|S^{\eta_i}||A|}{\beta_i}\right), \frac{1}{2\epsilon_i^2} \log\left(\frac{4|S^{\eta_i}|^2|A|}{\beta_i}\right)\right\}\Bigg\rceil. 
    \end{align}
     Let $\mathrm{Abs}_\ismdp$ be the abstraction procedure that, for each partition size $\eta_i,\epsilon_i$ and dataset $D^{(i)}$, returns the ISMDP abstraction $\Ucal_i := \mathrm{Abs}_\ismdp U(\eta_i, D^{(i)}, \epsilon_i)$ of System~\eqref{eq:sys} as per Definition~\ref{def:ismdp}. Then, $\lim_{i \to \infty}$ $\phi(\Ucal_i) = 0$ and, with confidence at least $1-\beta$,
\begin{itemize}
    \item The abstraction-refinement procedure $(\mathrm{Abs}_\ismdp, \eta)$ is asymptotically optimal,
    \item Algorithm~\ref{alg:algo} and $\mathrm{Abs}_\ismdp$ solve Problem~\ref{prob:problem} in finite time.
\end{itemize}
\end{theorem}
\begin{proof}{Proof:}
    Plugging the expressions for $N_i,\epsilon_i$ and $\beta_i$ in the upper bound on $\phi(\Ucal_i)$ given in Theorem~\ref{thm:ambiguity_diam_support}, it is evident that $\lim_{i\to \infty} \phi(\Ucal_i) = 0$. Let $(\underline p_T^i, \overline p_T^i,\pi^i)$ denote the outcomes of running robust value iteration on $\U_i$ as per Proposition~\ref{prop:RVI}. Next, assume that $\U_1, \U_2,\dots$ are all sound abstractions of System~\eqref{eq:sys}. Proposition~\ref{prop:RVI} then ensures that
    \begin{align*}
        \mathrm{Pr}_{x_0}^{\pi^i}[\varphi, T], \mathrm{Pr}_{x_0}^{*}[\varphi, T] \in [\underline p_T^i(s_0), \overline p_T^i(s_0)],\;\text{s.t.}\; s_0 = \rho^{\eta_i}(x_0),
    \end{align*}
    for all $x_0\in X$ and $i\in\naturals$. 
    By Theorem~\ref{thm:asymptotic_optimality_noconfidence} and the fact that $\phi(\Ucal_i) \to 0$, it follows that the abstraction-refinement procedure $(\mathrm{Abs}, \eta)$ is asymptotically optimal. Since $\lim_{i\to\infty}\max\{\overline p_T^i(x) - \underline p_T^i(x) : x\in X\} = 0$, Algorithm~\ref{alg:algo} terminates in finite time for some iteration number $i_\varepsilon$. Let $\underline p^\varepsilon_T,\overline p^\varepsilon_T$ and $\pi^\varepsilon$ be the outputs of Algorithm~\ref{alg:algo}, at iteration $i_\varepsilon$. Being sound bounds on the probability of satisfying $\varphi$ within $T$ time steps, they guarantee that $\pi^\varepsilon$ is an $\varepsilon$-optimal policy. By, Theorem~\ref{thm:soundness}, each $\Ucal_i$ is a sound abstraction of System~\eqref{eq:sys} with confidence at least $1-\beta_i$. By an union bound, the overall confidence of $\U_1, \U_2,\dots$ being all sound abstractions of System~\eqref{eq:sys} is at least $1-\sum_{i\in\naturals} \beta_i = 1-\beta$. Then, the aforementioned results regarding finite-time termination, asymptotic optimality and soundness of $(\underline p^\varepsilon_T, \overline p^\varepsilon_T, \pi^\varepsilon)$ also hold with the same confidence. Therefore Algorithm~\ref{alg:algo} solves Problem~\ref{prob:problem}. This concludes the proof.
\end{proof}

\end{document}